\documentclass[11pt]{article}

\usepackage[
    a4paper,
    top=2.0cm,
    bottom=2.0cm,
    left=2.7cm,
    right=2.7cm
]{geometry}

\usepackage{amsmath,amssymb,amsthm,mathtools}
\usepackage{setspace}
\usepackage{needspace}
\usepackage{etoolbox}
\usepackage{tikz}
\usetikzlibrary{plotmarks}
\usepackage[authoryear,round]{natbib}
\usepackage{lmodern}
\usepackage[T1]{fontenc}
\usepackage{silence}
\usepackage{microtype}
\usepackage{aliascnt}
\usepackage[hidelinks]{hyperref}
\usepackage[nameinlink,capitalize,noabbrev]{cleveref}

\theoremstyle{plain}
\newtheorem{theorem}{Theorem}[section]

\newaliascnt{proposition}{theorem}
\newtheorem{proposition}[proposition]{Proposition}
\aliascntresetthe{proposition}

\newaliascnt{lemma}{theorem}
\newtheorem{lemma}[lemma]{Lemma}
\aliascntresetthe{lemma}

\newaliascnt{corollary}{theorem}
\newtheorem{corollary}[corollary]{Corollary}
\aliascntresetthe{corollary}

\theoremstyle{definition}

\newtheorem{axiom}{Axiom}

\newaliascnt{definition}{theorem}

\aliascntresetthe{definition}

\theoremstyle{remark}

\newaliascnt{remark}{theorem}
\newtheorem{remark}[remark]{Remark}
\aliascntresetthe{remark}

\theoremstyle{definition}

\crefname{theorem}{Theorem}{Theorems}
\Crefname{theorem}{Theorem}{Theorems}

\crefname{proposition}{Proposition}{Propositions}
\Crefname{proposition}{Proposition}{Propositions}

\crefname{lemma}{Lemma}{Lemmas}
\Crefname{lemma}{Lemma}{Lemmas}

\crefname{corollary}{Corollary}{Corollaries}
\Crefname{corollary}{Corollary}{Corollaries}

\crefname{axiom}{Axiom}{Axioms}
\Crefname{axiom}{Axiom}{Axioms}

\crefname{definition}{Definition}{Definitions}
\Crefname{definition}{Definition}{Definitions}

\crefname{remark}{Remark}{Remarks}
\Crefname{remark}{Remark}{Remarks}

\crefname{example}{Example}{Examples}
\Crefname{example}{Example}{Examples}

\newcommand{\1}{\mathbf{1}}
\newcommand{\E}{\mathbb{E}}
\newcommand{\lotteries}{\mathcal{L}(I)}

\hypersetup{
    pdftitle={Level-Dependent Disappointment Preferences},
    pdfsubject={Working draft on axiomatic risk preferences},
    pdfkeywords={disappointment aversion, betweenness, certainty equivalents}
}

\title{\textbf{Level-Dependent Disappointment Preferences}}
\author{Kemal Ozbek\thanks{Department of Economics, University of Southampton, University Road, Southampton, S017 1BJ, United Kingdom. Email: mkemalozbek@gmail.com}}
\date{\today}

\begin{document}

\maketitle

\begin{abstract}
We axiomatize preferences over monetary lotteries in which the weight
on utility shortfalls relative to gains can vary with the certainty
equivalent. A cross-benchmark substitution axiom puts the local
utility indices implied by betweenness on a common scale.
Indifferences between binary lotteries and sure payoffs identify the
normalized utility index and, for each sure payoff, the probability of
the best prize in the matching best--worst lottery. We characterize
when the disappointment coefficient is nondecreasing or nonincreasing
in the certainty equivalent. Gul's Weak Independence holds exactly
when the coefficient is constant. Raising a common sure payoff can reverse the ranking of
two mixtures at a fixed probability of disappointment. In an insurance
calibration with fixed payoffs in the claim and no-claim states, a disappointment
coefficient that is nondecreasing in the certainty equivalent reproduces
three reported decision weights that depart from Gul's constant-coefficient
formula. We propose choice comparisons that
vary the certainty equivalent and the probability of disappointment separately.
\end{abstract}

{\small\textbf{Keywords.} Disappointment aversion, betweenness, certainty equivalents, cautious expected utility, insurance.}

\section{Introduction}

We study how the weight a decision maker assigns to a utility shortfall
varies with the certainty equivalent of a lottery. Early models of
disappointment compare realized utility with prior expectations
\citep{Bell1985,LoomesSugden1986}. In \citet{Gul1991}, outcomes below the
lottery's certainty equivalent count as disappointments, and a constant
coefficient determines the weight on a utility shortfall relative to an
equally large gain. In a binary lottery, fixing the probability of the
lower prize then fixes its decision weight. Utility curvature can still
change the attractiveness of a given monetary risk at different payoff
levels. Our model allows the decision weight itself to change when the
certainty equivalent changes.

Consider a lottery that pays \pounds0 or \pounds100 with equal
probability and another that pays \pounds10 or \pounds80 with equal
probability. Mix each with the same sure prize, assigning weight $3/4$
to the sure payoff. In \cref{sec:prize}, the mixture based on
the first lottery is preferred when the common sure payoff is \pounds60.
The mixture with the higher minimum payoff is preferred when it is
\pounds100. In each mixture the only shortfall is the low prize of the
original lottery, so the probability of disappointment stays at $1/8$.
The higher common payoff raises the certainty equivalents and increases
the relative weight on shortfalls enough to favor the lottery with the
higher minimum payoff. The first lottery is preferred
before mixing, so the ranking after mixing with \pounds100 violates
Gul's Weak Independence (see \cref{sec:gul-axioms}).

Experimental and field evidence motivate allowing this weight to vary.
\citet{AbdellaouiBleichrodt2007} reject a constant coefficient for
monetary gains, monetary losses, and life-years and explore dependence on
the probability of elation. In their monetary tasks, that probability
and the certainty equivalent rise together. \citet{FehrDudaEtAl2010}
find that estimated probability weights vary with the size of the
prizes. \citet{BarseghyanEtAl2013} find that Gul's
constant-coefficient formula cannot match the shape of the decision
weights estimated from insurance deductible choices. We use three of
their reported weights to calibrate the model with fixed claim and
no-claim payoffs in \cref{sec:insurance}.

Our representation measures gains and shortfalls using a utility index
$u$, normalized by $u(a)=0$ and $u(b)=1$ at the worst and best prizes
$a$ and $b$. For each sure prize $c$, $\pi(c)$ is the probability of
the best prize in the best--worst lottery indifferent to receiving $c$
for sure. Under expected utility with the same index, this probability
would be $u(c)$. If $\pi(c)>u(c)$, the decision maker requires better
odds of the best prize to give up the sure amount $c$, reflecting a
greater weight per unit of utility on shortfalls than on gains. If
$\pi(c)<u(c)$, the relative weight is greater on gains. We denote the
weight on a unit shortfall relative to a unit gain by $\lambda(c)$ and
derive it from the odds in \cref{sec:comparative}.

Betweenness supplies a local expected-utility index for comparisons with
each sure prize under continuity and stochastic dominance
\citep{Dekel1986,Chew1989}. The cross-benchmark substitution axiom compares
the effect of replacing a lottery component in two mixtures, each
made indifferent to a different sure payoff. When the prizes of the two
components all lie on one side of each benchmark, the replacement weakly
improves one mixture exactly when it weakly improves the other. The same
prizes can be gains at one benchmark and shortfalls at the other. This
restriction puts the local utility indices on the common scale $u$
and yields the representation of level-dependent disappointment
preferences (LDDP). Indifferences between best--worst lotteries and sure
payoffs identify $\pi$. Two further sets of binary lottery comparisons,
each at a fixed certainty equivalent, identify $u$.

We characterize when the disappointment coefficient is nondecreasing
or nonincreasing in the certainty equivalent and derive its effect on
the first-order insurance premium for a small risk. Within LDDP, a
constant disappointment coefficient is equivalent both to Gul's Weak
Independence and to agreement with rank-dependent utility on all binary
lotteries, including sure prizes. On the domain of all finite lotteries,
LDDP shares only expected-utility preferences with rank-dependent
utility and adaptive risk assessments. We also characterize which LDDP preferences admit a cautious
expected utility representation.

\Cref{sec:axioms} states the axioms, and \cref{sec:representation} gives
the representation and elicitation results. \Cref{sec:comparative}
studies the disappointment coefficient, comparative risk aversion,
diversification, and small risks. \Cref{sec:application} develops the
insurance applications and choice comparisons and relates the model to
experimental findings. \Cref{sec:relations} compares LDDP with other
models of risk preferences, including models of disappointment and
caution over the probability of exceeding a target. The appendix contains the proofs.

\section{Domain and axioms}\label{sec:axioms}

As in \citet{Gul1991}, let $I=[a,b]\subset\mathbb R$, with $a<b$, be the interval of possible monetary payoffs. The domain $\lotteries$ consists of finitely supported probability distributions on $I$, with the topology of weak convergence. We reduce compound lotteries to their induced distributions over prizes. Write $\delta_x$ for the sure prize $x$, and write
\(
B(t)=(1-t)\delta_a+t\delta_b
\) for all \(t\in[0,1]\),
for the binary lottery that pays $b$ with probability $t$ and $a$ otherwise. If $f$ is a function of the payoff, we write $\E_P f(X)$ for its expectation under $P$. 
Our primitive is a preference relation $\succeq$ on $\lotteries$.
We write $\succ$ for strict preference and $\sim$ for indifference.
We consider the following axioms for $\succeq$.

\begin{axiom}[Weak order]\label{ax:order}
The relation $\succeq$ is complete and transitive.
\end{axiom}

\begin{axiom}[Continuity]\label{ax:continuity}
For each \(Q\in\lotteries\), the sets
\(\{P:P\succeq Q\}\) and \(\{P:Q\succeq P\}\) are closed in the weak topology.
\end{axiom}

\begin{axiom}[Stochastic dominance]\label{ax:dominance}
If $P\ne Q$ and $P(X\le x)\le Q(X\le x)$ for every $x\in I$, then $P\succ Q$.
\end{axiom}

\begin{axiom}[Betweenness]\label{ax:between}
For $P,Q\in\lotteries$ and $\alpha\in(0,1)$, if $P\sim Q$ then
$P\sim\alpha P+(1-\alpha)Q\sim Q$. If $P\succ Q$ then
$P\succ\alpha P+(1-\alpha)Q\succ Q$.
\end{axiom}

\Crefrange{ax:order}{ax:dominance} give a unique certainty equivalent $C(P)\in I$ with $P\sim\delta_{C(P)}$. On the family $B(t)$, they give a unique $\pi(c)\in[0,1]$ such that
\begin{equation}
B(\pi(c))\sim\delta_c. \label{eq:best-worst}
\end{equation}

\begin{lemma}\label{lem:certainty-equivalents}
Under \crefrange{ax:order}{ax:dominance}, the maps $C$ and $\pi$ are continuous, and
$\pi$ is the inverse of $t\mapsto C(B(t))$.
\end{lemma}

\begin{axiom}[Cross-benchmark substitution]\label{ax:substitution}
Let $P,Q\in\lotteries$, $c,d,x,y\in I$, and $\alpha,\gamma\in(0,1]$.
At each benchmark $k\in\{c,d\}$, suppose all prizes in $P$ and $Q$
are at or below $k$, or all are at or above $k$. The sides may differ
across the two benchmarks.
If
\[
\alpha Q+(1-\alpha)\delta_x\sim\delta_c
\qquad\text{and}\qquad
\gamma Q+(1-\gamma)\delta_y\sim\delta_d,
\]
then
\[
\alpha P+(1-\alpha)\delta_x\succeq\delta_c
\quad\Longleftrightarrow\quad
\gamma P+(1-\gamma)\delta_y\succeq\delta_d.
\]
\end{axiom}

When replacing $Q$ with $P$, each mixture keeps the same sure payoff and the same
mixing probability. For example, let $P$ and $Q$ be lotteries over
intermediate prizes. Mixing $Q$ with a low sure payoff can yield a certainty
equivalent below every possible prize in $P$ or $Q$. Mixing $Q$ with a
high sure payoff can yield a certainty equivalent above all of those prizes.
The intermediate prizes are gains in the first comparison and shortfalls
in the second. The axiom requires that the replacement be weakly preferred
in both comparisons whenever it is weakly preferred in either.

Under \crefrange{ax:order}{ax:dominance}, dropping this restriction
on the prizes of $P$ and $Q$ makes \cref{ax:substitution} equivalent
to von Neumann--Morgenstern independence. To see this, take \(\gamma=1\), \(d=C(Q)\), and
\(c=C(\alpha Q+(1-\alpha)\delta_x)\). Unrestricted substitution then says
that mixing \(P\) and \(Q\) with the same sure prize at the same probability
preserves their ranking. To extend this to a common finitely supported
lottery with at least two prizes, write it as $R=(1-r)R'+r\delta_z$,
where $0<r<1$ and $R'$ has one fewer prize. For $0<\alpha<1$, write
\[
\alpha P+(1-\alpha)R
=(1-\eta)\bigl(\gamma P+(1-\gamma)R'\bigr)+\eta\delta_z,
\qquad
\eta=(1-\alpha)r,\quad \gamma=\frac{\alpha}{1-\eta}.
\]
The same decomposition applies to $Q$. By induction, the ranking is
preserved when both lotteries are mixed with $R'$ at weight $1-\gamma$.
Adding the same sure prize $z$ to the two mixtures preserves that
ranking. This proves full independence. Conversely,
under full independence, each of the two mixture comparisons in
\cref{ax:substitution} gives the same ranking as the comparison of \(P\) and \(Q\).

\paragraph{Binary substitution.} Under \crefrange{ax:order}{ax:between}, \cref{ax:substitution}
is equivalent to the following \emph{binary substitution condition}. Take
$a<c<x<y<z<d<b$, $\eta,\alpha,\gamma\in(0,1)$, and
$Q=(1-\eta)\delta_x+\eta\delta_z$. If $\alpha Q+(1-\alpha)\delta_a$
and $\alpha\delta_y+(1-\alpha)\delta_a$ are both indifferent to
$\delta_c$, and $\gamma Q+(1-\gamma)\delta_b$ is indifferent to
$\delta_d$, then $\gamma\delta_y+(1-\gamma)\delta_b$ is indifferent
to $\delta_d$. The proof of \cref{thm:representation} establishes this equivalence and
uses the binary substitution condition to construct a common 
utility scale from the benchmark-specific indices.

\section{Representation and elicitation}\label{sec:representation}

For $r\in\mathbb R$, let $r_+=\max\{r,0\}$. For any pair of continuous, strictly increasing functions $u,\pi:I\to[0,1]$ with $u(a)=\pi(a)=0$ and $u(b)=\pi(b)=1$, define, at an interior $c$,
\begin{align}
L(c)&=\frac{\pi(c)}{u(c)}, \qquad
R(c)=\frac{1-\pi(c)}{1-u(c)}, \label{eq:slopes}\\
\phi_c(x)&=R(c)(u(x)-u(c))_+
             -L(c)(u(c)-u(x))_+. \label{eq:centered}
\end{align}
At the endpoints set $\phi_a(x)=u(x)$ and $\phi_b(x)=u(x)-1$.

The centered index $\phi_c$ is the local utility index normalized to
zero at $c$. For an interior benchmark $c$, $(u(x)-u(c))_+/(1-u(c))$
expresses the utility gain from $x$ as a share of the maximum possible
gain, which comes from receiving $b$ instead of $c$. Likewise,
$(u(c)-u(x))_+/u(c)$ expresses the utility shortfall from $x$ as a
share of the maximum possible shortfall, which comes from receiving
$a$ instead of $c$. The index weights the first share by $1-\pi(c)$
and subtracts the second weighted by $\pi(c)$. Both shares are zero
at $x=c$. In utility units, $R(c)$ is the weight per unit of gain and
$L(c)$ is the weight per unit of shortfall.

The worst prize $a$ produces the largest possible utility shortfall
relative to $c$, so $\phi_c(a)=-\pi(c)$. The best prize $b$ delivers
the largest possible utility gain relative to $c$, so
$\phi_c(b)=1-\pi(c)$. Since $\phi_c(c)=0$, the index rises by
$\pi(c)$ from $a$ to $c$ and by one from $a$ to $b$. Thus $\pi(c)$
is the fraction of the total increase in the index that occurs
between $a$ and $c$. On the utility scale, the corresponding
fraction is $u(c)$. In the best--worst lottery $B(\pi(c))$ in
\eqref{eq:best-worst}, the expected weighted gain $\pi(c)[1-\pi(c)]$ exactly offsets
the expected weighted shortfall $[1-\pi(c)]\pi(c)$.

A pair $(u,\pi)$ as above gives a \emph{level-dependent disappointment representation} of a relation $\succeq$ on $\lotteries$ if, for all $P,Q\in\lotteries$, $P\succeq Q$ holds exactly when $C(P)\ge C(Q)$, where $C(P)$ is the unique $c\in I$ satisfying
\begin{equation}
\E_P\phi_c(X)=0. \label{eq:ce}
\end{equation}
Preferences admitting this representation are called \emph{level-dependent disappointment preferences} (LDDP).

\begin{theorem}\label{thm:representation}
For a relation $\succeq$ on $\lotteries$, the following are equivalent.
\begin{enumerate}
\item The relation satisfies \crefrange{ax:order}{ax:substitution}.
\item The relation admits a level-dependent disappointment representation  $(u,\pi)$.
\end{enumerate}
With the endpoint normalizations, the pair $(u,\pi)$ is unique.
\end{theorem}

\Crefrange{ax:order}{ax:between} give a centered index $g_c$ at each
interior benchmark $c$. For $a<c<d<b$, the binary substitution condition
implies that $g_c$ and $g_d$ are positive affine transforms of one another
on $[c,d]$.
Comparisons with further benchmarks yield affine relations separately on
$[a,c]$ and $[d,b]$. The coefficients may differ across the three intervals.
Aligning the local indices on their overlapping prize intervals gives the
common index $u$.
The index values at the endpoints and at the benchmark then give $g_c=\phi_c$ with $\phi_c$
as in \eqref{eq:centered}.

For each lottery $P$, the expected value $\E_P\phi_c(X)$ of the local
index decreases
strictly in $c$ and equals zero at $c=C(P)$. Since $C(\delta_c)=c$,
the representation gives
\begin{equation}
P\succeq\delta_c
\quad\Longleftrightarrow\quad
\E_P\phi_c(X)\ge 0. \label{eq:benchmark}
\end{equation}
The theorem concerns finitely supported lotteries. The equation for
the certainty equivalent also defines $C$ on all Borel probability measures on $I$, where it is
the unique weakly continuous extension of the certainty equivalent on
finite lotteries. This extension is used in the comparison with Lorenz
expected utility in \cref{sec:gul-extensions}.

\begin{proposition}\label{prop:elicitation}
Suppose the preference admits the representation in
\cref{thm:representation}. For each $c\in I$, $\pi(c)$ is the probability
$t$ for which $B(t)\sim\delta_c$, as in \eqref{eq:best-worst}.
Fix any two interior benchmarks $a<\ell<h<b$. The normalized utility
index $u$ is uniquely determined by the matching probabilities
$t_\ell(x)$ and $t_h(x)$ in
\begin{align*}
(1-t_\ell(x))\delta_a+t_\ell(x)\delta_x
    &\sim\delta_\ell, && x\in(\ell,b],\\
(1-t_h(x))\delta_x+t_h(x)\delta_b
    &\sim\delta_h, && x\in[a,h).
\end{align*}
The endpoint probabilities $t_\ell(b)=\pi(\ell)$ and $t_h(a)=\pi(h)$
are obtained from the indifferences involving best--worst lotteries above.
\end{proposition}

For a given $\pi$, every admissible $u$ gives the same certainty
equivalents for lotteries over the best and worst prizes,
$C(B(t))=\pi^{-1}(t)$. The additional indifferences in
\cref{prop:elicitation} identify $u$ by varying
one prize while holding the certainty equivalent fixed at either
$\ell$ or $h$.

In the trade-off sequence for gains used by
\citet{AbdellaouiBleichrodt2007}, fix two prizes $s>r$, a probability
$t\in(0,1)$, and a starting prize $x_0$. Given $x_{j-1}$, elicit $x_j$
from the indifference
\(
(1-t)\delta_s+t\delta_{x_{j-1}}
\sim
(1-t)\delta_r+t\delta_{x_j}.
\)
Use $x_j$ as the starting prize for the next comparison. Let $c_j$ be
the certainty equivalent shared by the two lotteries at step $j$.
If $s$ and $r$ lie below $c_j$ and $x_{j-1}$ and $x_j$ lie above it,
the extra weighted gain from raising the high prize offsets the extra
weighted shortfall from lowering the fixed prize. This gives
\[
u(x_j)-u(x_{j-1})
    =\frac{1-t}{t}\frac{L(c_j)}{R(c_j)}\bigl(u(s)-u(r)\bigr).
\]
Since $s$, $r$, and $t$ are fixed, the increments are equal exactly when
the ratio $L(c_j)/R(c_j)$ is the same at every benchmark $c_j$.

The indifferences involving best--worst lotteries determine the
local index values of $a$ at $\ell$ and $b$ at $h$. Each additional
matching probability therefore reveals the index value of the prize
being varied. On $[\ell,b]$,
the recovered index values are affine in $u$ with slope $R(\ell)$. On
$[a,h]$, they are affine in $u$ with slope $L(h)$. The overlap
$[\ell,h]$ lets us align the two scales, and normalization at
$a$ and $b$ then gives $u$ on $I$. The relative weight on shortfalls
can differ between the two benchmarks.

\section{Disappointment and risk attitudes}\label{sec:comparative}

\subsection{The relative weight on shortfalls}

For $c\in(a,b)$, let $\lambda(c)$ denote the relative weight on utility
shortfalls and $\beta(c)$ the disappointment coefficient. They satisfy
\begin{equation}
\lambda(c)=1+\beta(c)=\frac{L(c)}{R(c)}
        =\frac{\pi(c)}{1-\pi(c)}\frac{1-u(c)}{u(c)}. \label{eq:lambda}
\end{equation}
Divide the local index by $R(c)$ so that the weight per unit of gain is
one. In the best--worst lottery indifferent to $c$, the expected utility
gain $\pi(c)(1-u(c))$ then balances the expected weighted shortfall
$\lambda(c)(1-\pi(c))u(c)$. Solving for $\lambda(c)$ gives the ratio in
\eqref{eq:lambda} of the observed best-prize odds to the best-prize odds
under expected utility with the same index $u$.
Thus $\lambda(c)>0$ and $\beta(c)>-1$. Shortfalls receive at least as much
weight per unit of utility as gains exactly when $\pi(c)\ge u(c)$.
When $\pi=u$, the model reduces to expected utility (EU) with index $u$.
A constant $\lambda$ gives the representation of \citet{Gul1991}.

On the probability scale, rearranging \eqref{eq:lambda} gives
\(
\pi(c)-u(c)=\beta(c)(1-\pi(c))u(c).
\)
In the best--worst gamble indifferent to $c$, $a$ occurs with probability $1-\pi(c)$ and its utility shortfall is $u(c)$. For $\beta(c)>0$, the extra probability of $b$ raises expected utility by exactly the expected additional shortfall penalty. The gap $\pi(c)-u(c)$ thus combines the size and likelihood of the shortfall with the disappointment coefficient $\beta(c)$.

For $c\in(a,b)$, take the expected value of the index after dividing by
the slope $R(c)$ on gains
\begin{equation}
F_c(P)=\frac{\E_P\phi_c(X)}{R(c)}
      =\E_P\bigl[(u(X)-u(c))_+ -\lambda(c)(u(c)-u(X))_+\bigr]. \label{eq:score}
\end{equation}
Since $R(c)>0$, $F_c(P)$ and $\E_P\phi_c(X)$ have the same sign and
equal zero for the same lotteries. For a given $u$ and a positive
continuous function $\lambda$ on $(a,b)$, the implied best--worst
probability equivalent is
\begin{equation}
\pi(c)=\frac{\lambda(c)u(c)}{1-u(c)+\lambda(c)u(c)}.
\label{eq:pi-lambda}
\end{equation}
A higher sure prize requires a larger probability of the best prize for
indifference because stochastic dominance orders best--worst lotteries
by that probability.
A function $\lambda$ is admissible if it gives a strictly increasing
$\pi$ with limits $0$ as $c\downarrow a$ and $1$ as $c\uparrow b$. The
representation imposes these conditions directly on the primitive
$\pi$ and derives $\lambda$ from \eqref{eq:lambda}.

For a binary lottery with prizes $x<y$ and probability $q\in(0,1)$ of $x$,
let $c$ be its certainty equivalent. Solving \eqref{eq:score} for $u(c)$ gives
\begin{equation}
u(c)=(1-\omega)u(y)+\omega u(x),
\qquad
\omega=\frac{q\lambda(c)}{1-q+q\lambda(c)}.
\label{eq:binary-weight}
\end{equation}
Equivalently, the multiplier on the odds of the lower prize is
\begin{equation}
\frac{\omega/(1-\omega)}{q/(1-q)}=\lambda(c).
\label{eq:binary-odds}
\end{equation}
Once $u$ is elicited, an indifference between a binary lottery and
$\delta_c$ determines the weight
$\omega=(u(y)-u(c))/(u(y)-u(x))$ and hence $\lambda(c)$ via
\eqref{eq:binary-odds}. Section \ref{sec:insurance} uses these formulas to locate certainty equivalents on the utility scale and infer the relative weights on shortfalls from reported claim probabilities and decision weights.

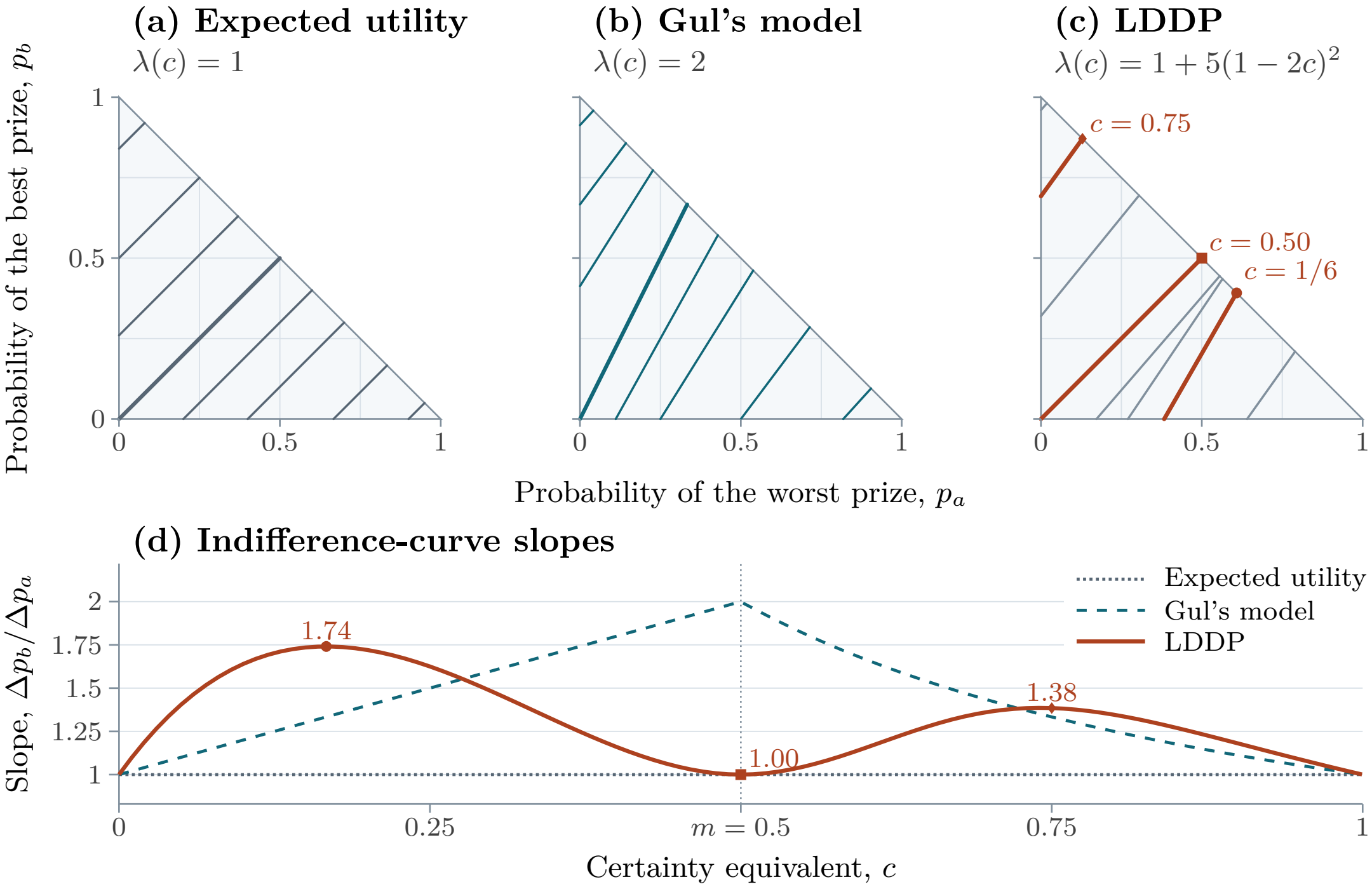
\begin{figure}[!htbp]
\centering
\definecolor{trianglegray}{HTML}{81909D}
\definecolor{trianglegrid}{HTML}{D9E1E8}
\definecolor{trianglefill}{HTML}{F5F8FA}
\definecolor{eucurve}{HTML}{576674}
\definecolor{gulcurve}{HTML}{116778}
\definecolor{lddpcurve}{HTML}{AD411F}
\begin{tikzpicture}[
    x=3.35cm, y=3.35cm,
    triangle edge/.style={draw=trianglegray, line width=.5pt},
    triangle grid/.style={draw=trianglegrid, line width=.35pt},
    triangle tick/.style={font=\scriptsize, text=black!75, inner sep=1.5pt},
    triangle title/.style={font=\small\bfseries, anchor=west},
    triangle formula/.style={font=\footnotesize, text=black!75, anchor=west},
    triangle label/.style={font=\scriptsize, text=lddpcurve, inner sep=2pt},
    slope eu/.style={eucurve, densely dotted, line width=.9pt},
    slope gul/.style={gulcurve, dashed, line width=.9pt},
    slope lddp/.style={lddpcurve, line width=1.2pt}
]
\pgfmathdeclarefunction{triangleweight}{2}{%
    \pgfmathparse{#1==0 ? 1 : (#1==1 ? 2 : 1+5*(1-2*#2)^2)}}
\pgfmathdeclarefunction{triangleslope}{2}{%
    \pgfmathparse{(triangleweight(#1,#2)*min(#2,0.5)+max(0,0.5-#2))/
        (1-max(#2,0.5)+triangleweight(#1,#2)*max(0,#2-0.5))}}
\foreach \panelindex/\panelshift/\paneltitle/\panelformula/\panelcolor in {
    0/0cm/{(a) Expected utility}/{$\lambda(c)=1$}/eucurve,
    1/4.8cm/{(b) Gul's model}/{$\lambda(c)=2$}/gulcurve,
    2/9.6cm/{(c) LDDP}/{$\lambda(c)=1+5(1-2c)^2$}/trianglegray%
}{
    \begin{scope}[xshift=\panelshift]
    \fill[trianglefill] (0,0) -- (1,0) -- (0,1) -- cycle;
    \foreach \position in {0.25,0.5,0.75}{
        \draw[triangle grid] (\position,0) -- (\position,{1-\position})
          (0,\position) -- ({1-\position},\position);
    }
    \draw[triangle edge] (0,0) -- (1,0) -- (0,1) -- cycle;
    \foreach \benchmark/\marked/\markshape/\benchmarklabel in {
        0.05/0/*/{},
        {1/6}/1/*/{$c=1/6$},
        0.30/0/*/{},
        0.40/0/*/{},
        0.50/2/square*/{$c=0.50$},
        0.63/0/*/{},
        0.75/1/diamond*/{$c=0.75$},
        0.92/0/*/{}
    }{
        \pgfmathsetmacro{\certainty}{\benchmark}
        \pgfmathsetmacro{\shortfallweight}{triangleweight(\panelindex,\certainty)}
        \pgfmathsetmacro{\bestprob}{
            \shortfallweight*\certainty/(1-\certainty+\shortfallweight*\certainty)}
        \pgfmathsetmacro{\midscore}{
            \bestprob
            + (1-\bestprob)*max(0,0.5-\certainty)/(1-\certainty)
            - \bestprob*max(0,\certainty-0.5)/\certainty}
        \pgfmathsetmacro{\lowedge}{max(0,(\midscore-\bestprob)/\midscore)}
        \pgfmathsetmacro{\highedge}{max(0,(\bestprob-\midscore)/(1-\midscore))}
        \def\contourcolor{\panelcolor}
        \def\contourwidth{.65pt}
        \ifnum\marked=2
            \def\contourwidth{1.15pt}
        \fi
        \ifnum\panelindex=2
            \ifnum\marked>0
                \def\contourcolor{lddpcurve}
                \def\contourwidth{1.25pt}
                \draw[lddpcurve, only marks, mark=\markshape, mark size=1.4pt]
                    plot coordinates {({1-\bestprob},\bestprob)};
                \node[triangle label, anchor=south west]
                    at ({1-\bestprob},\bestprob) {\benchmarklabel};
            \fi
        \fi
        \draw[\contourcolor, line width=\contourwidth, line cap=round]
            (\lowedge,\highedge) -- ({1-\bestprob},\bestprob);
    }
    \foreach \tick in {0,0.5,1}{
        \draw[triangle edge] (\tick,0) -- (\tick,-0.024)
          (0,\tick) -- (-0.024,\tick);
        \node[triangle tick, below] at (\tick,-0.025) {$\tick$};
        \ifnum\panelindex=0\relax
            \node[triangle tick, left] at (-0.025,\tick) {$\tick$};
        \fi
    }
    \node[triangle title] at (0,1.23) {\paneltitle};
    \node[triangle formula] at (0,1.105) {\panelformula};
    \end{scope}
}
\node[font=\footnotesize, rotate=90] at (-0.31,0.50)
    {Probability of the best prize, $p_b$};
\node[font=\footnotesize] at ([xshift=4.8cm]0.5,-0.235)
    {Probability of the worst prize, $p_a$};

\begin{scope}[yshift=-5.5cm, x=12.95cm, y=1.8cm]
    \node[triangle title] at (0,2.34) {(d) Indifference-curve slopes};
    \foreach \tick in {1,1.25,1.5,1.75,2}{
        \draw[triangle grid] (0,\tick) -- (1,\tick);
        \draw[triangle edge] (0,\tick) -- (-0.008,\tick);
        \node[triangle tick, left] at (-0.009,\tick) {$\tick$};
    }
    \draw[triangle edge] (0,2.22) -- (0,0.83) -- (1,0.83);
    \foreach \tick/\ticklabel in {0/{0},0.25/{0.25},0.5/{m=0.5},0.75/{0.75},1/{1}}{
        \draw[triangle edge] (\tick,0.83) -- (\tick,0.78);
        \node[triangle tick, below] at (\tick,0.78) {$\ticklabel$};
    }
    \draw[triangle edge, densely dotted] (0.5,0.83) -- (0.5,2.22);
    \draw[slope eu] (0,1) -- (1,1);
    \draw[slope gul] plot[domain=0:1, samples=101] (\x,{triangleslope(1,\x)});
    \draw[slope lddp] plot[domain=0:1, samples=101] (\x,{triangleslope(2,\x)});
    \foreach \benchmark/\markshape/\labelanchor in {
        {1/6}/*/south,0.50/square*/south west,0.75/diamond*/south%
    }{
        \pgfmathsetmacro{\certainty}{\benchmark}
        \pgfmathsetmacro{\contourslope}{triangleslope(2,\certainty)}
        \draw[lddpcurve, only marks, mark=\markshape, mark size=1.4pt]
            plot coordinates {(\certainty,\contourslope)};
        \node[triangle label, anchor=\labelanchor] at (\certainty,\contourslope)
            {$\pgfmathprintnumber[fixed, precision=2, zerofill]{\contourslope}$};
    }
    \fill[white] (0.76,1.67) rectangle (1.01,2.22);
    \foreach \height/\linestyle/\model in {
        2.13/{slope eu}/{Expected utility},
        1.95/{slope gul}/{Gul's model},
        1.77/{slope lddp}/{LDDP}
    }{
        \draw[\linestyle] (0.77,\height) -- (0.825,\height);
        \node[font=\scriptsize, anchor=west] at (0.83,\height) {\model};
    }
    \node[font=\footnotesize, rotate=90] at (-0.08,1.53)
        {Slope, $\Delta p_b/\Delta p_a$};
    \node[font=\footnotesize] at (0.5,0.45) {Certainty equivalent, $c$};
\end{scope}
\end{tikzpicture}
\caption[Indifference curves and their slopes]{Panels (a)--(c) show
indifference curves for prizes $0,\tfrac12,1$ and $u(x)=x$. Panel (d)
plots their slopes against the certainty equivalent. The values at
$c=0$ and $c=1$ are limiting slopes, since those indifference sets
consist of single vertices. The LDDP slope peaks at $c=1/6$, below the
middle prize $m=1/2$. The other markers indicate $c=1/2$ and $c=3/4$.}
\label{fig:probability-triangle}
\end{figure}

\paragraph{Indifference curves in a probability triangle.}
Fix three prizes $a<m<b$ and plot the probabilities $p_a$ and $p_b$ of
the worst and best prizes. The probability of the middle prize is
$p_m=1-p_a-p_b$. By \eqref{eq:ce}, the lotteries indifferent to
$\delta_c$ satisfy
\(
p_a\phi_c(a)+p_m\phi_c(m)+p_b\phi_c(b)=0.
\)
For a fixed $c$, this equation is affine in $(p_a,p_b)$. Each indifference curve in
panels (a)--(c) of \cref{fig:probability-triangle} is a straight line with slope
$(\phi_c(m)-\phi_c(a))/(\phi_c(b)-\phi_c(m))$.

Expected utility gives parallel indifference curves. With constant $\beta>0$, Gul's
model gives slopes that increase up to $m$ and decrease above it. With
constant $\beta<0$, these directions reverse.
The LDDP example uses $\lambda(c)=1+5(1-2c)^2$ and keeps $\beta(c)$
nonnegative at every benchmark. The matching probability $\pi$ increases
strictly from zero to one.\footnote{With $t=1-2c$, the derivative of
the best-prize odds $c\lambda(c)/(1-c)$ in the matching lottery is
$\bigl(2/27+5(t-1/3)^2(t+5/3)\bigr)/(1-c)^2>0$. The odds tend to zero
and infinity at the two endpoints.} For $c\le m=\tfrac12$, the slope
of the indifference curve is $1+10c(1-2c)^2$. It increases to $47/27$ at
$c=1/6$, then falls to $1$ at $m$, where the LDDP and EU indifference
curves coincide. The slope
rises again just above $m$. The peak at $c=1/6$ in panel (d) occurs
strictly below $m$, where Gul's constant-coefficient model gives
monotone slopes.

Setting $\lambda(c)=1$ throughout an interior interval gives a region
where LDDP and EU have the same indifference curves. If a lottery's EU
certainty equivalent under $u$ lies in that interval, its expected
index in \eqref{eq:score} equals zero at the same benchmark.
\citet[Section~4.4]{Sarver2018} obtains regions of EU preferences as
risk exposure varies. In LDDP the region is bounded by the indifference
curves at the endpoints of the interval.

\subsection{Identifying changes in the disappointment coefficient}

Fix $a<c<d<b$. Take $t\in(0,1)$, $P=B(t)$ and
$Q=(1-t)\delta_x+t\delta_y$ with \(x\in (a,c)\) and \(y \in (d,b)\). Suppose
$P\sim Q\sim\delta_c$. 
Let
\(
P^+=\alpha P+(1-\alpha)\delta_b \;\text{and}\;
Q^+=\alpha Q+(1-\alpha)\delta_b
\)
where $\alpha\in(0,1)$ makes $P^+\sim\delta_d$. 
Replacing $P$ by $Q$ raises the low prize and lowers the high prize,
initially leaving value unchanged. Mixing $P$ with $\delta_b$ raises its
certainty equivalent from $c$ to $d=C(P^+)$. This benchmark $d$ lies
strictly between the low and high prizes of both original lotteries and
is used to evaluate $Q^+$.

\begin{proposition}\label{prop:monotone}
For every pair $c<d$ in the interior of $I$, there exist $t,x,y,\alpha$
satisfying the conditions above. For every resulting pair of mixtures
$P^+,Q^+$,
\begin{equation}
Q^+\succeq P^+\quad\Longleftrightarrow\quad
\beta(d)\ge\beta(c), \label{eq:monotone-test}
\end{equation}
with strict preference and indifference corresponding to strict increase
and equality.
\end{proposition}
Consequently, $\beta$ is nondecreasing (respectively,
nonincreasing) on $(a,b)$ if and only if $Q^+\succeq P^+$ (respectively,
$P^+\succeq Q^+$) for every interior pair $c<d$ and every choice of
$t,x,y,\alpha$ satisfying the conditions above.
\Cref{prop:gul} uses these comparisons to characterize Gul's
constant-$\beta$ subclass of LDDP.

\paragraph{Varying the benchmark at a fixed probability of disappointment.}
Let $P$ and $Q$ have the same high-prize probability $t$ and prizes ordered as $x_P<x_Q<y_Q<y_P$, where $x_i$ and $y_i$ are the low and high prizes of lottery $i$. Mix each lottery with the sure prize $z$, keeping weight $\alpha$ on the original lottery. Denote the mixtures by $P_z$ and $Q_z$, and let $c_z=C(P_z)$. If $c_z\in(x_Q,y_Q)$, then
\begin{align}
F_{c_z}(Q_z)-F_{c_z}(P_z)
={}&\alpha(1-t)\lambda(c_z)\bigl(u(x_Q)-u(x_P)\bigr) \notag\\
 &-\alpha t\bigl(u(y_P)-u(y_Q)\bigr).
\label{eq:fixed-shortfall-probability}
\end{align}
The sign gives the ranking since $F_{c_z}(P_z)=0$. The common prize cancels in the difference. Varying $z$ at fixed $\alpha$ changes $c_z$ and can change the ranking. If both certainty equivalents stay in $(x_Q,y_Q)$ and $z$ exceeds both of them in each comparison, the probability of disappointment is $\alpha(1-t)$ throughout. A strict reversal from favoring $P_z$ to favoring $Q_z$ as $z$ rises then reveals an increase in the disappointment coefficient. Section \ref{sec:prize} illustrates this comparison with a ranking reversal at a fixed probability of disappointment.

\subsection{Comparative risk aversion}

For two preferences with the same utility index $u$, a higher
$\pi(c)$ means that a higher probability of the best prize is
required to make the best--worst lottery indifferent to the sure
payoff $c$. This comparison extends to all lotteries.

\begin{proposition}\label{prop:comparison}
Let $C_i$ be represented by $(u_i,\pi_i)$, and let $\lambda_i$ be given by \eqref{eq:lambda}, for $i=1,2$. Then $C_2(P)\le C_1(P)$ for every $P$ if and only if, for all $a\le x<c<y\le b$,
\begin{equation}
\frac{u_2(y)-u_2(c)}{u_1(y)-u_1(c)}
\ \le\
\frac{\lambda_2(c)}{\lambda_1(c)}
\frac{u_2(c)-u_2(x)}{u_1(c)-u_1(x)}. \label{eq:secant}
\end{equation}
If $u_1=u_2$, this is equivalent to $\pi_2(c)\ge\pi_1(c)$ for all $c$.
\end{proposition}

For example, comparison with the risk-neutral preference gives a necessary
and sufficient condition for $C(P)\le\E_P X$ for every $P$. 
The required
inequality at $x<c<y$ is
\(
\frac{u(y)-u(c)}{y-c}\le
  \lambda(c)\frac{u(c)-u(x)}{c-x}.
\)
Concavity of $u$ and $\beta(c)\ge 0$ at every interior $c$ suffice. The condition also shows how a greater relative weight on shortfalls can offset an increase in the secant slope of $u$ across a benchmark.

\paragraph{Diversification.}\label{par:diversification}
For $P,Q\in\lotteries$, write $P\succeq_{\mathrm{SOSD}}Q$ if
\(
\E_P v(X)\ge \E_Q v(X)
\)
for every continuous, nondecreasing, concave function $v:I\to\mathbb R$.
A preference respects \emph{second-order stochastic dominance} (SOSD)
if $P\succeq_{\mathrm{SOSD}}Q$ implies $P\succeq Q$.

Let $X_1$ and $X_2$ be monetary payoffs on a common finite probability
space and write $C(X)$ for the certainty equivalent of the distribution
of $X$. A preference \emph{favors diversification}
\citep[p.~1351]{Sarver2018} if, for every such pair and every $\alpha\in[0,1]$,
\[
C\bigl(\alpha X_1+(1-\alpha)X_2\bigr)
\ge \min\{C(X_1),C(X_2)\}.
\]
The average is taken separately in each state. For example, the
equal-weight average of $(a,b)$ and $(b,a)$ pays $(a+b)/2$ for sure.

\begin{proposition}\label{prop:diversification}
For a preference with an LDDP representation $(u,\pi)$, the following
are equivalent.
\begin{enumerate}
\item The preference respects SOSD.
\item The preference favors diversification.
\item For every $c\in I$, $\phi_c$ is concave in the monetary prize.
\item The utility index $u$ is concave and $\beta(c)\ge 0$ for every
$c\in(a,b)$.
\end{enumerate}
\end{proposition}

Thus the joint conditions on $u$ and $\beta$ that suffice for
$C(P)\le\E_P X$ characterize both SOSD and diversification within LDDP.
CEU preferences that respect SOSD also favor diversification, since
their representing indices can be chosen concave
\citep[Theorem~3]{CerreiaVioglioEtAl2015}.

\citet[Section~4.2]{Sarver2018} obtains different equilibrium risk
exposures for consumers with identical endowments and identical
preferences that respect SOSD. The two chosen allocations are
strictly preferred to their statewise average, which equals the
common endowment. By \cref{prop:diversification}, under LDDP and SOSD
the common endowment is itself optimal when it is a statewise average
of two optimal allocations on the same budget line.

\subsection{Willingness to insure a small risk}

Let a household with mean wealth $w\in(a,b)$ face the lottery
$P_{w,\varepsilon}$ that pays $w-\varepsilon$ or $w+\varepsilon$ with
equal probability. Full insurance at premium $m$ yields the sure payoff
$w-m$. The reservation premium is
$m_\varepsilon=w-C(P_{w,\varepsilon})$ and can be negative.
A positive value is the maximum
amount the household would pay to remove the risk. A negative value
means it would require compensation of $-m_\varepsilon$ to give up
the gamble.

\begin{proposition}\label{prop:small-risk}
If $u$ is differentiable at $w$ with $u'(w)>0$, then
\begin{equation}
\lim_{\varepsilon\downarrow 0}
\frac{w-C(P_{w,\varepsilon})}{\varepsilon}
=\frac{\lambda(w)-1}{\lambda(w)+1}
=\frac{\beta(w)}{2+\beta(w)}. \label{eq:small-risk}
\end{equation}
\end{proposition}

By \eqref{eq:small-risk}, the limiting ratio of the insurance premium
to the size of the gain or loss depends on the disappointment
coefficient alone. With constant $\beta$ and positive
marginal utility, this first-order willingness to pay for insurance is
the same at every wealth level where $u$ is differentiable. With
level-dependent $\beta$, it can rise or fall with wealth.

\paragraph{A small risk added to background risk.}
Let $X$ be background wealth with finite support in $(a,b)$ and
certainty equivalent $c$. Let a finite-valued risk $Z$ be independent
of $X$ and satisfy $\E Z=0$. Define the reservation premium
$m_\varepsilon$, which may be negative, by indifference between
$X-m_\varepsilon$ and $X+\varepsilon Z$.

\begin{proposition}\label{prop:background-risk}
Suppose every background payoff differs from $c$ and $u$ is
differentiable with positive derivative at each background payoff.
For sufficiently small $\varepsilon>0$, the premium $m_\varepsilon$
exists uniquely and
\[
\lim_{\varepsilon\downarrow0}\frac{m_\varepsilon}{\varepsilon}=0.
\]
If $u$ is twice continuously differentiable near the background
payoffs, the premium is of order at most $\varepsilon^2$.
\end{proposition}

If the added risk is sufficiently small, the resulting payoffs remain
on their original sides of the benchmark. The weight on small changes
in utility is then the same within each background state. With twice
continuously differentiable $u$, curvature within these states
enters at second order.

\citet[Section~4.3 and Table~I]{Sarver2018} considers background wealth
of \$293{,}000 or \$307{,}000 with equal probability. Take $u$ to be
an affine normalization of log utility and set a constant
$\lambda\approx1.05084$ to match Sarver's ORA2 calibration. At sure
wealth of \$300{,}000, the gain required for indifference between
accepting and declining a 50--50 gamble with a loss of \$100 is
\$105.12. We refer to this as the break-even gain.
The background certainty equivalent is then about \$299{,}745. At an
added gain of around \$100, both outcomes of the added gamble stay
on the same side of this benchmark within each background state.
At wealth $x$, the log-utility break-even gain against a loss of
\$100 is $100x/(x-100)$. The local index assigns positive weights to
the changes in log utility in the two wealth states, so the LDDP break-even gain lies
between their break-even gains. It is about \$100.03, compared with
\$105.25 in Sarver's ORA2 specification with the same background risk.

\section{Applications and testable implications}\label{sec:application}

\subsection{Decision weights in insurance deductible choices}\label{sec:insurance}

\citet{BarseghyanEtAl2013} estimate decision weights from household choices of automobile and homeowners insurance deductibles. Their baseline estimates assign claim probabilities $q$ of $0.02$, $0.05$, and $0.10$ decision weights $\omega$ of $0.08$, $0.11$, and $0.16$, respectively. They find that reproducing the shape of the estimated weights requires departing from Gul's constant-coefficient formula. \Cref{tab:insurance-weights} translates their reported weights into the coefficients implied by \eqref{eq:binary-odds}.

\begin{table}[htbp]
\centering
\caption{Coefficients implied by reported insurance decision weights}
\label{tab:insurance-weights}
\begin{tabular}{cccc}
\hline
Claim probability $q$ & Claim weight $\omega$ & $u(c)$ at fixed prizes & Implied $\beta(c)$\\
\hline
$0.02$ & $0.08$ & $0.92$ & $3.26$\\
$0.05$ & $0.11$ & $0.89$ & $1.35$\\
$0.10$ & $0.16$ & $0.84$ & $0.71$\\
\hline
\end{tabular}

\smallskip
\begin{minipage}{0.93\linewidth}
\footnotesize The reported claim probabilities and weights are from \citet[p.~2501]{BarseghyanEtAl2013}. The last two columns use $u(x)=0$ and $u(y)=1$, where $x<y$ are the fixed payoffs in the
claim and no-claim states, respectively. They are computed using \eqref{eq:binary-weight} and \eqref{eq:binary-odds}.
\end{minipage}
\end{table}

The three weights can be reproduced with a single nondecreasing function $\beta$ of the certainty equivalent in binary insurance lotteries with fixed payoffs in the claim and no-claim states. Take an interval whose endpoints are the claim and no-claim payoffs. Fix a continuous, strictly increasing utility index on this interval and normalize its endpoint values to zero and one. Each weight in the table requires $c=u^{-1}(1-\omega)$, so the implied $\beta(c)$ rises with $c$. 
Interpolating between the three coefficients and extending by constants to the endpoints gives a continuous nondecreasing function $\beta$. The implied function $\pi$ in \eqref{eq:pi-lambda} is admissible because $\lambda(c)$ is positive and nondecreasing and the odds $u(c)/(1-u(c))$ of the best prize in the lottery that
matches $c$ under expected utility with index $u$ increase strictly. At a lower claim probability, the benchmark lies nearer the no-claim
payoff and the multiplier on the claim odds is weakly larger. At the
three calibration points, the multiplier is strictly larger when the
claim probability is lower. The decision weight on the claim still
falls as the claim becomes rarer.

This calibration uses the reported decision weights as targets and
holds the payoffs in the claim and no-claim states fixed. The underlying field data
vary in premiums, deductibles, and claim probabilities. Fitting the
model to each household's choices across contracts would require a
common utility index $u$ and a common function $\beta$ across that
household's contracts. \citet{BarseghyanEtAl2013} also note that their estimated distortions can reflect differences between assessed and perceived claim probabilities.

\subsection{Experimental variation in the disappointment coefficient}

\citet{AbdellaouiBleichrodt2007} reanalyze monetary lottery choices from
\citet{Abdellaoui2000} and hypothetical life-year choices from
\citet{BleichrodtPinto2000}. In the choices over monetary gains, the
share of the 40 subjects with a positive estimated coefficient rises
from $37.5\%$ in the task with the lowest sure amount to $97.5\%$ in
the task with the highest sure amount. The monetary tasks elicit the
high-prize probabilities that make binary lotteries with fixed endpoint
prizes indifferent to successively higher sure amounts. By stochastic
dominance, the high-prize probability rises with the certainty equivalent
in these comparisons.

An increasing $\beta(c)$ can turn positive as the certainty equivalent
rises. If the benchmark at which this happens differs across subjects,
the share with a positive coefficient can rise as the sure amount increases.
For an individual, the sign change can generate a switch from
overweighting to underweighting the better prize. For example, on
$[0,1]$ with $u(c)=c$, the admissible function
$\beta(c)=c-\tfrac12$ gives $\pi(1/2)=1/2$. For $B(t)$ with $0<t<1/2$,
the certainty equivalent is below $1/2$, so $\beta(C(B(t)))<0$ and the
decision weight on the better prize exceeds $t$. For $1/2<t<1$, the
decision weight is below $t$. Under a constant $\beta$, the comparison
between the decision weight and the objective probability is the same
throughout.

The coefficients estimated from choices over monetary gains use a utility scale with equal increments
along the trade-off sequence. The analysis following \cref{prop:elicitation}
shows how those increments can vary under LDDP. The reported patterns
therefore provide a qualitative comparison. One way to recover $u$
under LDDP is to elicit the two sets of indifferences in
\cref{prop:elicitation}. Given $u$, indifference between a binary
lottery and the sure payoff $c$ identifies $\lambda(c)=1+\beta(c)$ through \eqref{eq:binary-odds}.

\citet{FehrDudaEtAl2010} raise the prizes of lotteries over gains at fixed
probabilities. In their estimated prospect-theory model, the increase in
relative risk aversion over gains comes mainly from changes in probability
weights, with little change in estimated utility curvature. Under LDDP,
raising the prizes increases the certainty equivalent. With increasing
$\beta(c)$, this increases the relative weight on shortfalls while the
objective probability of disappointment stays fixed in the binary
comparisons.

\subsection{Changing the common prize}\label{sec:prize}

Return to the two lotteries in the introduction. Take $I=[0,100]$ in
pounds and set $u(x)=x/100$. Use the following function $\beta$, including
its continuous extension to the endpoints: \(\beta(c)=0\) if \(0\le c\le 60,\;\) \(\beta(c)=(c-60)/5\) if \(60<c<70,\;\) and \(\beta(c)=2\) if \( 70\le c\le 100 \).

The corresponding multiplier $\lambda=1+\beta$ is admissible by \eqref{eq:pi-lambda}. The original lotteries and their mixtures with the common prize are
\begin{align*}
P&=\tfrac12\delta_0+\tfrac12\delta_{100},
& P_z&=\tfrac14P+\tfrac34\delta_z,\\
Q&=\tfrac12\delta_{10}+\tfrac12\delta_{80},
& Q_z&=\tfrac14Q+\tfrac34\delta_z.
\end{align*}
Lottery $Q$ offers a higher minimum payoff at the cost of a lower maximum payoff.
\Cref{tab:reversal} reports the certainty equivalents and probabilities of disappointment.

\begin{table}[htbp]
\centering
\caption{Certainty equivalents and probabilities of disappointment before and after mixing}
\label{tab:reversal}
\begin{tabular}{lcccc}
\hline
Lottery comparison & \shortstack{CE of first\\lottery} &
\shortstack{CE of second\\lottery} & \shortstack{Preferred\\lottery} &
\shortstack{Probability of\\disappointment}\\
\hline
Original lotteries & \pounds50.00 & \pounds45.00 & $P$ & $1/2$\\
Common sure payoff \pounds0 & \pounds12.50 & \pounds11.25 & $P_0$ & $7/8$\\
Common sure payoff \pounds60 & \pounds57.50 & \pounds56.25 & $P_{60}$ & $1/8$\\
Common sure payoff \pounds100 & \pounds70.00 & \pounds71.00 & $Q_{100}$ & $1/8$\\
\hline
\end{tabular}

\smallskip
\begin{minipage}{0.93\linewidth}
\footnotesize The certainty equivalents (CEs) are shown in $(P,Q)$
order for the original lotteries and in $(P_z,Q_z)$ order for mixtures
with common sure payoff $z$. The two lotteries in each row have the
same probability of disappointment, meaning the probability of a
payoff strictly below the lottery's own certainty equivalent.
\end{minipage}
\end{table}

At common sure payoffs of \pounds60 and \pounds100, the probability of
disappointment is $1/8$ and the conditions for
\eqref{eq:fixed-shortfall-probability} hold. Replacing $P$ with $Q$
raises the minimum payoff by \pounds10 and lowers the maximum payoff
by \pounds20. Both changes occur with the same probability. Thus $Q_z\succ P_z$ if
$\lambda(C(P_z))>2$, and $P_z\succ Q_z$ if $\lambda(C(P_z))<2$. The
multiplier is $1$ at $C(P_{60})$ and $3$ at $C(P_{100})$.

The original lotteries assign the same probability weight to the
elation component, and their original prizes
remain on their respective sides of the benchmarks at $z=100$. Since
$P\succ Q$, the comparison $Q_{100}\succ P_{100}$ violates Gul's Weak
Independence (\cref{sec:gul-axioms}). The reversal between $z=0$ and
$z=100$ also violates Basic Lottery Independence (BLI) in \eqref{eq:bli},
since the common prizes are the two endpoint lotteries $B(0)$ and $B(1)$.
The same function $\beta$ affects willingness to pay for insurance
against a small symmetric gamble. By \eqref{eq:small-risk}, as the size
$\varepsilon$ of the gain or loss goes to zero, the ratio of the
insurance premium to $\varepsilon$ tends to zero at a mean payoff of
\pounds55 and to $1/2$ at \pounds75. The probability of the low outcome
is $1/2$ at both levels.

\subsection{Separating benchmark and probability dependence}

In the insurance calibration, changing the claim probability also
changes the certainty equivalent. The multipliers implied by the
reported decision weights are therefore consistent with dependence on
either the claim probability $q$ or the certainty equivalent $c$.
We propose two sets of choice comparisons to test restrictions on
models that assign a single relative weight to utility shortfalls.
The first uses the common-prize example to vary the certainty
equivalent while holding the probability of disappointment fixed.
The second varies that probability across binary lotteries with a
common certainty equivalent.

\paragraph{Varying the benchmark at a fixed probability of disappointment.}
For the same participant, compare each of $P_{60},Q_{60},P_{100},Q_{100}$
with sure amounts to find its certainty equivalent or bound it within
an interval. Check that each lies strictly between
\pounds10 and \pounds80 and below its common sure payoff, which fixes the
probability of disappointment at $1/8$.

For the probability-only comparison, suppose the same utility index
$u$ is used for all four lotteries. At the certainty equivalent $C(M)$
of each lottery $M$, suppose the expected index in \eqref{eq:score}
equals zero with the multiplier replaced by $m(q_M)>0$, where
$q_M=\Pr_M(X<C(M))$ is that lottery's own probability of
disappointment. Under the bounds above, all four multipliers equal
$m(1/8)$. Write $k=m(1/8)$. The two certainty-equivalent equations
at each common sure payoff $z$ then give
\[
u(C(Q_z))-u(C(P_z))
=\frac{k\bigl(u(10)-u(0)\bigr)-\bigl(u(100)-u(80)\bigr)}{7+k}.
\]
The common sure payoff cancels, so the ranking is the same at both
values of $z$. A strict reversal rules out this probability-only
specification, including the case of a constant multiplier.

Within LDDP, \eqref{eq:fixed-shortfall-probability} implies that
$P_{60}\succeq Q_{60}$ and $Q_{100}\succeq P_{100}$ require
$\lambda(C(P_{60}))\le\lambda(C(P_{100}))$, with strict inequality if
either comparison is strict. Reversing both comparisons reverses the
inequality. Nonoverlapping intervals for the two certainty equivalents
establish which lottery in the pair is strictly preferred.

The comparison concerns a single multiplier on shortfalls. Raising
the common sure payoff can change its position in the prize ranking,
so a fixed RDU transformation can also generate a reversal.\footnote{For example, take affine utility and a
piecewise linear upper-tail transformation through $W(1/8)=0.14$,
$W(3/4)=0.71$, and $W(7/8)=0.76$, with $W(0)=0$ and $W(1)=1$. The
certainty equivalents in pounds are $(51.2,50.8)$ at the lower common sure payoff
and $(76,77.4)$ at the higher one, ordered as $(P_z,Q_z)$ in each
case. All four satisfy the required bounds on the certainty equivalents.}

\paragraph{Varying the probability of disappointment at a fixed benchmark.}
Fix a sure amount $c$. For each of several prize pairs $x<c<y$, vary the
probability $q$ of the low prize $x$ until the person is indifferent
between the binary lottery and receiving $c$ for sure. Choose pairs that
yield different values of $q$. Elicit these indifferences separately from
the observations used to identify $(u,\pi)$ in \cref{prop:elicitation}. For
example, take $c\notin\{\ell,h\}$ and use pairs of interior prizes. Given
the elicited $u$, each of these indifferences gives the ratio of
decision-weight odds to objective odds for the lower prize
\(
\widehat{\lambda}
=\frac{1-q}{q}\frac{u(y)-u(c)}{u(c)-u(x)},
\)
by \eqref{eq:binary-odds}. Since every comparison holds the certainty
equivalent fixed at $c$, LDDP predicts the same multiplier across all
prize pairs. It also predicts that this common value equals the
$\lambda(c)$ computed from the independently elicited $u(c)$ and
$\pi(c)$ in \eqref{eq:lambda}. This is a joint test of LDDP and the
elicited utility index. A discrepancy rejects that joint prediction.
Agreement is also consistent with a probability-dependent multiplier
that takes the value $\lambda(c)$ at the sampled probabilities.

\section{Relations to other models of risk preferences}\label{sec:relations}

\begin{figure}[!htbp]
\centering
\scalebox{0.85}{%
\begin{tikzpicture}[
    x={\dimexpr\linewidth/415\relax}, y=1pt,
    font=\small, line width=.7pt,
    class/.style={font=\small\bfseries, inner sep=1pt},
    note/.style={font=\footnotesize, inner sep=1pt, align=left},
    leader/.style={->, >=stealth, draw=black!75, line width=.55pt},
    contact/.style={draw=teal!56!black, line width=.7pt},
    callout/.style={class, text=teal!56!black, draw=teal!56!black,
        fill=teal!7, rounded corners=7pt, minimum size=17pt, minimum width=37pt},
    declare function={
        wux(\angle)=238-59*(1-cos(\angle));
        betbottom(\x)=110-100*sqrt(max(0,1-((\x-123)/115)^2));
        lddpbottom(\x)=110-63*sqrt(max(0,1-((\x-142)/96)^2));
        wuy(\angle)=(betbottom(wux(\angle))+lddpbottom(wux(\angle)))/2
            +.36*(lddpbottom(wux(\angle))-betbottom(wux(\angle)))*sin(\angle);
    }
]
\coordinate (eu) at (238,110);
\def\betregion{(123,110) ellipse [x radius=115, y radius=100]}
\def\lddpregion{(142,110) ellipse [x radius=96, y radius=63]}
\def\ceuregion{(eu)
    .. controls (238,133.196) and (190.095,174.996) .. (131,203.36)
    .. controls (71.905,231.724) and (24,235.916) .. (24,212.72)
    .. controls (24,189.524) and (71.905,147.724) .. (131,119.36)
    .. controls (190.095,90.996) and (238,86.804) .. cycle}
\def\upperenveloperegion{(eu)
    .. controls (238,69) and (172,41) .. (124,54)
    .. controls (88,63) and (55,76) .. (53,99)
    .. controls (51,122) and (105,128) .. (151,108.5)
    .. controls (193,90) and (238,85) .. cycle}
\def\gulpositive{(eu)
    .. controls (220,139) and (178,158) .. (156,146)
    .. controls (139,135) and (172,118) .. (195,115)
    .. controls (216,113) and (231,109.5) .. cycle}
\def\gulnegative{(eu)
    .. controls (238,76) and (188,47) .. (158,75)
    .. controls (143,89) and (150,101) .. (176,95)
    .. controls (202,89) and (238,83) .. cycle}
\def\wuregion{
    plot[smooth, variable=\angle, domain=0:180, samples=37]
        ({wux(\angle)},{wuy(\angle)})
    -- plot[smooth, variable=\angle, domain=180:360, samples=37]
        ({wux(\angle)},{wuy(\angle)})
    -- cycle}
\fill[black!3] \betregion;
\fill[orange!11] \ceuregion;
\fill[blue!7] \lddpregion;
\fill[green!12] \upperenveloperegion;
\fill[teal!11] \wuregion;
\begin{scope}
    \clip \lddpregion;
    \fill[orange!52!blue!15] \ceuregion;
\end{scope}
\fill[violet!17] \gulpositive;
\fill[violet!17] \gulnegative;
\draw[black!53, dashed] \betregion;
\draw[blue!47!black] \lddpregion;
\draw[orange!55!black] \ceuregion;
\draw[green!38!black] \upperenveloperegion;
\draw[violet!67!black] \gulpositive;
\draw[violet!67!black] \gulnegative;
\draw[contact] \wuregion;
\node[class, text=black!73] at (29,105) {BET};
\node[class, text=blue!47!black] at (84,130) {LDDP};
\node[note, text=violet!65!black] at (181,83) {\textbf{Gul}\enspace $\beta<0$};
\node[note, text=violet!65!black] at (185,132) {\textbf{Gul}\enspace $\beta>0$};
\node[class, text=orange!48!black] at (62,209) {CEU};
\node[class, text=teal!56!black] at (166,34) {WU};
\node[note, align=center] at (131,158)
    {\textbf{LDDP} $\boldsymbol{\cap}$ \textbf{CEU}\\$L,R$ nonincreasing};
\node[note, align=center, text=green!30!black] at (109,94)
    {\textbf{LDDP} $\boldsymbol{\cap}$ \textbf{upper envelope}\\$L,R$ nondecreasing};

\foreach \modelname/\y/\angle in {ARA/188/44, RDU/150/22, CPT/112/2, QU/74/-21}{
    \node[callout] (model-\modelname) at (365,\y) {\modelname};
    \draw[contact] (model-\modelname.west) to[out=180,in=\angle] (eu);
}
\node[note, anchor=west] (expected) at (268,58) {\textbf{EU}\enspace $\pi=u$};
\draw[leader, shorten >=2.8pt] (expected.west) -- (eu);
\fill (eu) circle [radius=2.5pt];

\node[note, anchor=west] (mean) at (280,25)
    {\textbf{LDDP} $\boldsymbol{\cap}$ \textbf{YDT}\\
        Expected monetary payoff $\E_P X$};
\draw[black!55, line width=.5pt] (expected.south west) |- (mean.west);
\end{tikzpicture}%
}
\caption[Intersections of risk preference models]{Intersections on the domain
of all finite lotteries on $I$. The EU point denotes the class of
expected-utility preferences. The callout lines from ARA, RDU, CPT,
and QU mark where each of these classes intersects LDDP.}
\label{fig:model-relations}
\end{figure}
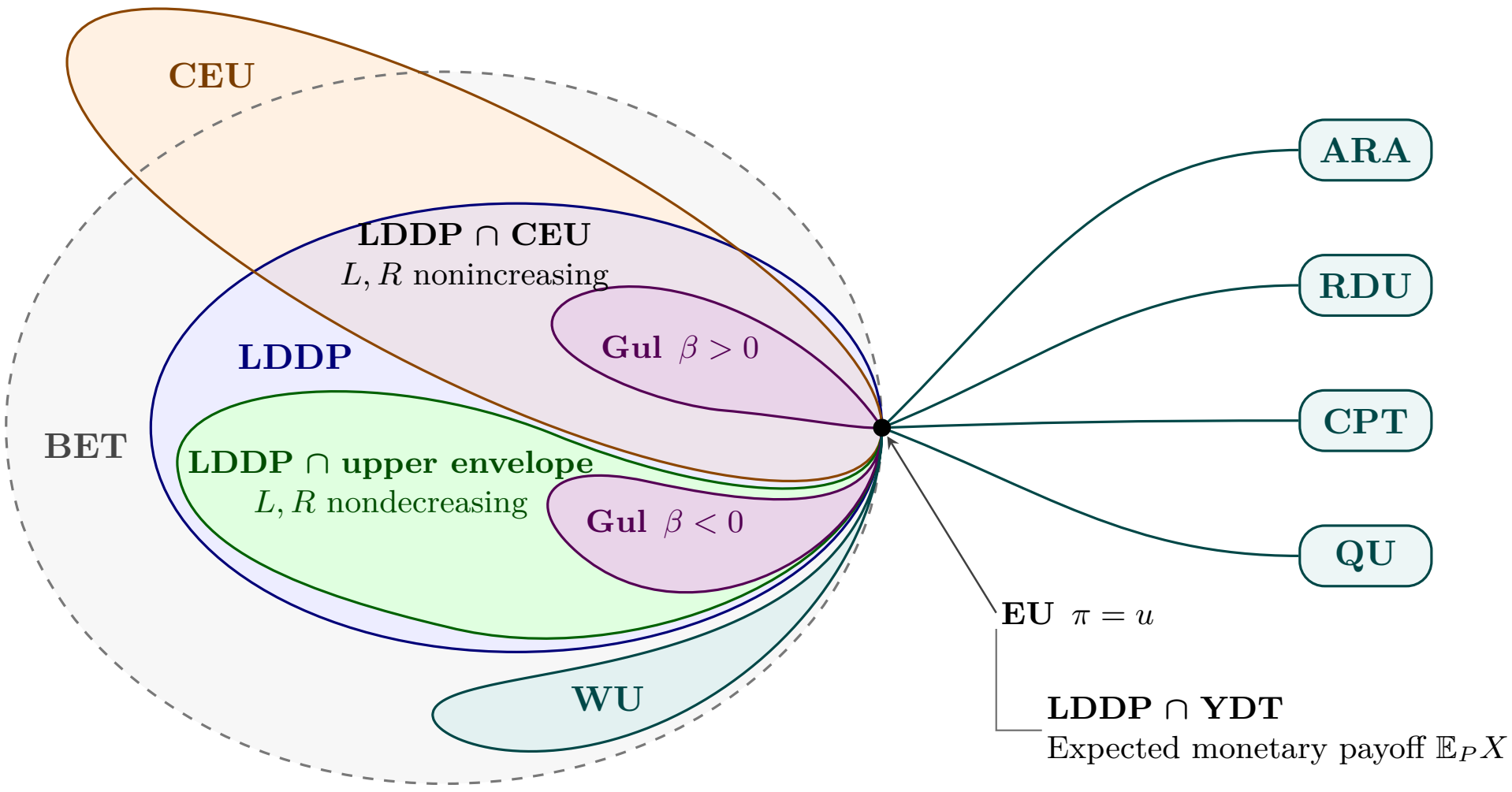

The intersections in \cref{fig:model-relations} refer to the domain
of all finite lotteries on $I$. The betweenness region (BET) consists
of preferences satisfying \crefrange{ax:order}{ax:between}, which yield
the implicit expected-utility representation of
\citet[Proposition~1]{Dekel1986} on our domain. Cross-benchmark
substitution (\cref{ax:substitution}) defines the LDDP subclass within BET.
On binary lotteries, the entire constant-$\beta$ class agrees with rank-dependent
utility as stated in \cref{prop:rdu}.

CEU denotes cautious expected utility, and EU denotes expected
utility. Gul's constant-$\beta$ class consists of the violet regions and EU,
with exactly its $\beta\ge 0$ part in CEU. On a common nonnegative prize
interval, the violet regions and the EU point also give the intersection
of LDDP with Lorenz expected utility (see
\hyperref[sec:gul-extensions]{Extensions and overlaps}). The
green upper-envelope intersection (\cref{cor:upper-envelope}) meets the
CEU overlap at EU.
The EU dot also gives the LDDP intersections with adaptive risk assessments
(ARA), rank-dependent utility (RDU, including probability-based Choquet
utility), fixed-reference cumulative prospect theory (CPT), weighted utility
(WU), and quadratic utility (QU). Preferences under the
choice-acclimating personal equilibrium of \citet{KoszegiRabin2007}
also share EU with LDDP when the gain--loss-neutral case is included. On the same domain, LDDP also intersects each of
target-attainment disappointment preferences (TADP) and cautious
probability weighting (CPW) at EU (\cref{sec:attainment-models}). The WU
region depicts weighted utility satisfying \crefrange{ax:order}{ax:dominance}.
The intersection with Yaari's dual theory (YDT) consists of the preference
that ranks lotteries by expected monetary payoff.
\subsection{Gul's model and its extensions}\label{sec:gul-axioms}


In the notation of this paper, an \emph{elation--disappointment decomposition} of $P$ is a triple $(s,G,S)$ with $s\in[0,1]$ and $G,S\in\lotteries$ such that \(P=sG+(1-s)S,\;\)\(\operatorname{supp}(G)\subseteq[C(P),b],\) and \(\operatorname{supp}(S)\subseteq[a,C(P)].\)
Probability mass at $C(P)$ may be assigned to either component or split between them. \citet[pp.~670--672]{Gul1991} uses these decompositions in Weak Independence and Symmetry.

\paragraph{Weak Independence (Gul, Axiom 3).}
For $P_1,P_2\in\lotteries$, $\alpha\in[0,1]$, and $z\in I$, let
$M_i=\alpha P_i+(1-\alpha)\delta_z$ for $i=1,2$. Suppose each $P_i$ has a decomposition $(s,G_i,S_i)$ with the same probability weight $s$ on the elation component. Assume the components remain on their respective sides of the new benchmarks, so that
\(
\operatorname{supp}(G_i)\subseteq[C(M_i),b]\) and 
\(\operatorname{supp}(S_i)\subseteq[a,C(M_i)]
\) for \(i=1,2.\)
Then $P_1\succeq P_2$ implies $M_1\succeq M_2$.

Gul's constant-$\beta$ representation satisfies \cref{ax:substitution}.
Gul calls preferences with a constant negative $\beta$ elation-loving
\citep[p.~673]{Gul1991}.
In our characterization, cross-benchmark substitution puts gains and
shortfalls on a common utility scale and permits the slope ratio in
\eqref{eq:lambda} to vary.

\begin{proposition}\label{prop:gul}
An LDDP preference satisfies Gul's Weak Independence if and only if
$\beta$ is constant on $(a,b)$.
\end{proposition}

\begin{remark}\label{rem:symmetry}
Every LDDP preference satisfies Gul's
\hyperref[app:gul-symmetry]{Symmetry axiom}, which preserves the
ranking of two lottery components when they are compared first as
elations and then as disappointments in mixtures with the best or
worst sure prize, with the same probability weight on the elation
component. Weak Independence alone permits separate utility
scales for gains and shortfalls. For example, on $[0,1]$ let
$C(P)$ be the benchmark $c$ at which the expected value of the
following local index equals zero:
\(
\psi_c(x)=(x-c)_+-(c^2-x^2)_+.
\)
This preference satisfies Weak Independence. It violates both Symmetry and cross-benchmark substitution.
\end{remark}

\subsubsection*{Extensions and overlaps}\label{sec:gul-extensions}

LDDP lets the relative weight on shortfalls vary with the certainty equivalent.
Routledge and Zin allow the disappointment cutoff to differ from the
certainty equivalent, and Nehring varies the power applied to utility
gains and shortfalls.

In the generalized disappointment aversion model of
\citet{RoutledgeZin2010}, the certainty equivalent $c$ on a prize
interval with $0<a<b$ is the solution to
\[
\E_P\!\left[v(X)-v(c)-\theta\bigl(v(\delta c)-v(X)\bigr)_+\right]=0,
\]
where $0<\delta\le 1$, $\theta\ge 0$, and $v$ is a continuous,
strictly increasing utility index on $[\delta a,b]$. The cutoff $\delta c$ moves with the certainty equivalent,
and the penalty coefficient $\theta$ is fixed. When $\delta<1$, a
sufficiently small symmetric risk around an interior $w>0$ has both prizes
above the cutoff, since $w-\varepsilon>\delta(w+\varepsilon)$ for small
$\varepsilon$. Its certainty equivalent is then the EU certainty equivalent
under $v$. If $v'(w)>0$, the first-order insurance premium is zero. If $v$ is also
twice continuously differentiable near $w$, the magnitude of the premium
is bounded by a constant times $\varepsilon^2$ for small $\varepsilon$.
By \cref{prop:small-risk}, LDDP gives a strictly positive first-order
insurance premium when $u$ is differentiable at $w$ with $u'(w)>0$
and $\beta(w)>0$.

In Nehring's two-parameter model, described by
\citet[Section~5.2]{GulPesendorfer2023Lorenz}, the certainty equivalent
remains the cutoff. The certainty equivalent $c$ makes the expected value of the following
local index equal to zero
\(
(v(x)-v(c))_+^{r}-\rho(v(c)-v(x))_+^{r},
\) with \( r>0,\; \rho>0,\)
where $v$ is a continuous, strictly increasing prize index. On binary
lotteries with high-prize probability $t\in(0,1)$, this gives a decision
weight $W(t)$ on the high prize with odds
\(
\frac{W(t)}{1-W(t)}
=\left(\frac{t}{\rho(1-t)}\right)^{1/r}.
\)
The exponent $1/r$ governs the elasticity of the decision-weight odds with
respect to the probability odds.

\begin{proposition}\label{prop:gul-extensions}
\begin{enumerate}
\item On the domain of finite lotteries over a positive prize interval,
LDDP and generalized disappointment aversion share only EU preferences
for $0<\delta<1$. At $\delta=1$ they share Gul's class with constant
$\beta\ge 0$.
\item On the domain of all finite lotteries, the preferences that LDDP
shares with Nehring's two-parameter model are those in Gul's class with
constant $\beta>-1$, obtained at $r=1$ and $\rho=1+\beta$.
\end{enumerate}
\end{proposition}

Since LDDP satisfies
betweenness, the second result also gives its intersection with Lorenz
expected utility on a common nonnegative prize interval. By
\citet[Theorem~5]{GulPesendorfer2023Lorenz}, the betweenness subclass of
Lorenz expected utility is precisely Nehring's two-parameter model. Thus
the intersection again consists of Gul's constant-$\beta$ preferences.

\subsection{Cautious expected utility}

A cautious expected utility preference \citep{CerreiaVioglioEtAl2015} compares lotteries by a lower envelope of EU certainty equivalents. For a strictly increasing continuous utility index $v$, write
\(
C_v^{\mathrm{EU}}(P)=v^{-1}\!\bigl(\E_Pv(X)\bigr).
\)
The lower envelope has the form $C(P)=\inf_{v\in\mathcal V}C_v^{\mathrm{EU}}(P)$ for a nonempty family $\mathcal V$.

A related behavioral condition is negative certainty independence (NCI) \citep{Dillenberger2010}, which requires
\begin{equation}
P\succeq\delta_c
\quad\Longrightarrow\quad
\alpha P+(1-\alpha)Q\succeq\alpha\delta_c+(1-\alpha)Q \label{eq:nci}
\end{equation}
for all $P,Q\in\lotteries$, $c\in I$, and $\alpha\in[0,1]$.

\Needspace{10\baselineskip}
\begin{proposition}\label{prop:cautious}
Within the model of \cref{thm:representation}, the following are equivalent.
\begin{enumerate}
\item The preference admits a cautious expected utility representation.
\item The preference satisfies NCI.
\item Both $L(c)=\pi(c)/u(c)$ and $R(c)=(1-\pi(c))/(1-u(c))$ are nonincreasing in $c$ on $(a,b)$.
\end{enumerate}
When these hold, the preference has the representation
\begin{equation}
C(P)=\min_{d\in I}\phi_d^{-1}\!\bigl(\E_P\phi_d(X)\bigr). \label{eq:cautious}
\end{equation}
The minimum is attained at $d=C(P)$.
\end{proposition}

\citet[Theorem~4]{CerreiaVioglioEtAl2020} derive the lower-envelope
representation for betweenness preferences satisfying NCI.\footnote{
\citet{Maccheroni2002} studies a related maxmin representation under
risk, in which a lottery is evaluated by the minimum of its expected
utilities across a family of utility indices. In cautious expected
utility, each expected utility is first converted to a monetary
certainty equivalent, and the lower envelope is taken over those
equivalents.} The
monotonicity of $L$ and $R$ specializes their local-index condition
\citep[Proposition~10]{CerreiaVioglioEtAl2020} to the elicited primitives
$(u,\pi)$.

The slope condition and the endpoint normalizations give $L(c)\ge 1\ge R(c)$, so $\beta(c)\ge 0$ at every interior $c$. For constant $\beta$, the slope condition holds exactly when $\beta\ge 0$. Thus the CEU intersection with Gul's model consists of its disappointment-averse preferences, including EU at $\beta=0$. A positive level-dependent $\beta(c)$ can violate the slope condition. On $[0,1]$ with $u(c)=c$, the choice $\lambda(c)=1+c$ gives
\(
\pi(c)=\frac{c+c^2}{1+c^2}\) and
\( L(c)=\frac{1+c}{1+c^2}.
\)

This $\pi$ is strictly increasing, and $\beta$ is positive at every interior $c$. Yet $L$ increases near zero. Under the two slope conditions, the disappointment coefficient can increase or decrease with the certainty equivalent. For instance, $u(c)=c$ and $\pi(c)=\sqrt c$ on $[0,1]$ give $L(c)=1/\sqrt c$ and $R(c)=1/(1+\sqrt c)$. Both slopes decrease, and $\beta(c)=1/\sqrt c$ decreases as well. For an increasing case, keep $u(c)=c$ and take $\pi(c)=c+\tfrac12c(1-c)$ on $[0,1]$. Then $L(c)=\tfrac32-\tfrac12c$ and $R(c)=1-\tfrac12c$ both decrease, while $\beta(c)=1/(2-c)$ increases.

An upper envelope of EU certainty equivalents has the form
$C(P)=\sup_{v\in\mathcal V}C_v^{\mathrm{EU}}(P)$ for a nonempty
family $\mathcal V$. The corresponding behavioral condition is positive
certainty independence (PCI) \citep[Remark~1 and Proposition~10]{CerreiaVioglioEtAl2020},
which requires
\begin{equation}
P\preceq\delta_c
\quad\Longrightarrow\quad
\alpha P+(1-\alpha)Q\preceq\alpha\delta_c+(1-\alpha)Q
\label{eq:pci}
\end{equation}
for all $P,Q\in\lotteries$, $c\in I$, and $\alpha\in[0,1]$.

\begin{corollary}\label{cor:upper-envelope}
Within LDDP, the following are equivalent.
\begin{enumerate}
\item The preference admits an upper-envelope representation by EU
certainty equivalents.
\item The preference satisfies PCI.
\item Both $L(c)$ and $R(c)$ are nondecreasing in $c$ on $(a,b)$.
\end{enumerate}
When these hold,
\[
C(P)=\max_{d\in I}\phi_d^{-1}\!\bigl(\E_P\phi_d(X)\bigr),
\]
and the maximum is attained at $d=C(P)$.
\end{corollary}

Reflecting the prize interval and reversing the preference turns the
upper envelope into a cautious expected utility representation. The slope condition implies
$L(c)\le 1\le R(c)$ and hence $\beta(c)\le 0$ at each interior $c$.
For constant $\beta$, it holds exactly when $\beta\le 0$.

\subsection{Rank-dependent and cumulative representations}

Under rank-dependent utility (RDU), ordered prizes $x_1<\cdots<x_n$ receive decision weights from a single increasing transformation $W$ of upper-tail probabilities \citep{Quiggin1982,Wakker1994}. If $s_i=P(X\ge x_i)$ and $s_{n+1}=0$, the value is
\(
\sum_{i=1}^n \bigl[W(s_i)-W(s_{i+1})\bigr]v(x_i),
\)
where $W:[0,1]\to[0,1]$ is continuous, strictly increasing and fixes $0,1$, and $v$ is a continuous, strictly increasing prize index. On an objective-risk domain, a Choquet expected utility representation with a capacity that depends only on event probabilities also takes this cumulative form \citep{Schmeidler1989,GhirardatoMarinacci2001}.

Our model also admits a cumulative expression. For a nondegenerate lottery $P$, let $c=C(P)$, let $G_P$ be its cumulative distribution function, and let $m=P(X<c)$. Then \eqref{eq:score} gives
\begin{equation}
u(c)=\int u(x)\,dG_P^*(x),\qquad
G_P^*(x)=\frac{G_P(x)+\beta(c)\min\{G_P(x),m\}}{1+\beta(c)m}. \label{eq:cumulative}
\end{equation}
This is the distribution obtained by multiplying the probabilities of prizes below $c$ by $1+\beta(c)$ and rescaling all probabilities to sum to one. The cumulative transformation in \eqref{eq:cumulative} depends on $P$ through its certainty equivalent and its probability of disappointment.

\begin{proposition}\label{prop:rdu}
A preference in \cref{thm:representation} agrees with an RDU preference on all binary lotteries, including sure prizes, if and only if $\lambda$ is constant. In this case the RDU index is a positive affine transform of $u$, and its upper-tail weight is
\begin{equation}
W(t)=\frac{t}{t+\lambda(1-t)}. \label{eq:rdu-weight}
\end{equation}
Agreement on all finite lotteries holds if and only if the preference is EU.
\end{proposition}

For constant $\lambda$, \eqref{eq:rdu-weight} gives the binary representation emphasized by \citet{GhirardatoMarinacci2001}. The proof of the converse uses variation in both prizes. If observations are limited to $B(t)$ and sure prizes, every pair $(u,\pi)$ is consistent with the RDU weight $W(t)=u(\pi^{-1}(t))$. Varying each prize on its side of a given certainty equivalent shows that a common $W$ across these choices forces a constant $\lambda$. A three-prize mixture establishes the result for all finite lotteries and illustrates the broader incompatibility between non-EU RDU and betweenness \citep[Theorem~24]{Wakker1994}.

Yaari's dual theory fixes the RDU prize index to be affine in money
\citep{Yaari1987}. By \cref{prop:rdu}, agreement on all finite lotteries
requires the identity probability transformation. The intersection is
therefore the preference that ranks lotteries by expected monetary payoff.

In the fixed-reference cumulative prospect theory (CPT) class considered
here \citep{TverskyKahneman1992}, the value index is continuous and strictly
increasing, with arbitrary curvature and value zero at the reference
payoff. The probability weighting functions for gains and losses, $w_+$ and
$w_-$, are continuous, strictly increasing, and fix $0$ and $1$. For lotteries
entirely on the gain side, CPT takes the RDU form with upper-tail
weight $W(t)=w_+(t)$. For lotteries entirely on the loss side, the
upper-tail weight is $W(t)=1-w_-(1-t)$, since CPT applies $w_-$ to
lower-tail probabilities. On any nondegenerate subinterval on one side,
normalizing $u$ at the new endpoints rescales both utility gaps in
\eqref{eq:score} by the same positive factor. The restricted LDDP representation thus retains
$\lambda(c)$ at its interior benchmarks. If the models agree on all
finite lotteries, \cref{prop:rdu} forces $\lambda(c)=1$ at every interior
benchmark on either side of the reference payoff. Continuity gives the
same equality at an interior reference payoff. Conversely, identity
transformations and a value index affine in the EU index on $I$ give
a CPT representation of every EU preference. Thus on the domain of all
finite lotteries the two models share exactly the EU preferences.

\subsection{Adaptive risk assessments}

In the adaptive risk assessments model of \citet{Ozbek2023}, a decision maker chooses a utility index for evaluating a lottery and pays a cost for adopting it. Each available utility index $v$ has $v(a)=0$ and $v(b)=1$. The value of $P$ is
\(
V(P)=\max_v\bigl\{\E_Pv(X)-k(v)\bigr\},
\)
where $k(v)$ is the cost of adopting $v$.

\paragraph{Basic Lottery Independence (BLI).}
The axiom of \citet[Axiom~4]{Ozbek2023} requires that for all $P,Q\in\lotteries$, $s,t\in[0,1]$, and $\alpha\in(0,1)$,
\begin{equation}
\begin{aligned}
\alpha P+(1-\alpha)B(s)&\succeq \alpha Q+(1-\alpha)B(s)\\
&\Longrightarrow\quad
\alpha P+(1-\alpha)B(t)\succeq \alpha Q+(1-\alpha)B(t).
\end{aligned}
\label{eq:bli}
\end{equation}
Exchanging $s$ and $t$ yields the reverse implication. Every ARA preference satisfies BLI because
\[
V\bigl(\alpha P+(1-\alpha)B(t)\bigr)
=(1-\alpha)t+\max_v\{\alpha\E_Pv(X)-k(v)\}.
\]
The term $(1-\alpha)t$ cancels in the comparison with the corresponding mixture of $Q$.

\begin{proposition}\label{prop:ara}
Within the model of \cref{thm:representation}, BLI in \eqref{eq:bli} holds if and only if $\pi=u$. Thus the intersection with adaptive risk assessments on the monetary interval is EU.
\end{proposition}

On a finite prize set, \citet[Proposition~2]{Ozbek2023} characterizes EU
within ARA by No Desire for Basic Lotteries, which is the indifference
clause of \cref{ax:between}. On the monetary interval, BLI gives the
result by equating the normalized local indices across benchmarks.

\subsection{Weighted utility and quadratic utility}

Weighted utility \citep{Chew1983} evaluates a lottery by
$\E_P[w(X)v(X)]/\E_P w(X)$, where $v$ is a prize index and $w(x)>0$ for
each prize $x$. The local index for comparisons with the benchmark $c$ is $w(x)(v(x)-v(c))$.
Quadratic utility \citep{ChewEpsteinSegal1991} evaluates $P$ by
$\E[K(X,Y)]$, where $X$ and $Y$ are independent draws from $P$ and the
kernel $K:I\times I\to\mathbb R$ satisfies $K(x,y)=K(y,x)$.

\begin{proposition}\label{prop:weighted-quadratic}
If a preference in \cref{thm:representation} has a weighted utility representation or a quadratic utility representation on the domain of all finite lotteries, then $\pi=u$. EU admits both representations.
\end{proposition}

When $\beta$ is nonzero at some benchmark, its continuity gives three
distinct benchmarks with a change in the slope of the local index
at each. On a suitable probability simplex, the three indifference
hyperplanes have linearly independent normal vectors. The normals of
weighted utility all lie in the span of two vectors. A quadratic functional
constant on the three hyperplanes must be affine on that simplex, which
would make the hyperplanes parallel.

\citet{Chew1989} also studies semi-implicit weighted utility. Let
$w_-(x)$ and $w_+(x)$ be the prize-dependent weights below and above $c$,
respectively. The local index is $w_-(x)(x-c)$ for $x<c$, zero for
$x=c$, and $w_+(x)(x-c)$ for $x>c$. In \eqref{eq:centered}, each side of
the benchmark has a common slope in utility units, and the ratio of
slopes $L(c)/R(c)$ can vary with $c$.

For choice-acclimating personal equilibrium in
\citet{KoszegiRabin2007}, the chosen lottery also supplies the reference
distribution. In the one-dimensional case, a lottery $P$ is evaluated by
\[
\E\!\left[m(X)+\mu\bigl(m(X)-m(Y)\bigr)\right],
\quad X,Y\text{ independently drawn from }P,
\]
where $m$ is consumption utility and $\mu$ is gain--loss utility.
Symmetrizing the integrand gives a quadratic utility kernel. Thus, by
\cref{prop:weighted-quadratic}, preferences under choice-acclimating
personal equilibrium can agree with LDDP on all finite lotteries only
when they are EU. In the gain--loss-neutral
case, $\mu(z)=-\mu(-z)$, so the expected gain--loss term is zero and the
ranking is EU.

The model is also compatible with frameworks that use general
betweenness indices for risk. In expected balanced uncertain utility
\citep{GrantRoordaYang2025}, the restriction to risk uses the balanced
utility of sets containing one outcome. Using the best--worst
probability $t=\pi(c)$ to index benchmarks, the corresponding index for
the set containing only $x$ is $\phi_{\pi^{-1}(t)}(x)$. The balance
condition holds at $t=\pi(C(P))$. Our axioms concern choices under
objective risk. Evaluating sets with more than one possible outcome
requires additional assumptions on the uncertainty domain.

\subsection{Preferences over probabilities of exceeding a target}
\label{sec:attainment-models}

Draw a utility target $T$ uniformly on $[0,1]$ and let
$Z_P(t)=\Pr_P(u(X)>t)$ be the probability of exceeding target $t$ under $P$.

Fixed-target averaging \citep{CastagnoliLiCalzi1996} evaluates a lottery
by the average probability of exceeding the target, taken over a fixed
distribution of targets.
Here a sure prize $x$ exceeds a fraction $u(x)$ of the targets, so
\[
\E_T Z_P(T)=\E_P u(X).
\]
This gives the expected-utility ranking with index $u$, which LDDP
also gives when $\pi=u$.

Target-attainment disappointment preferences (TADP) \citep{OzbekTADP2026}
apply the LDDP rule to the distribution of $Z_P(T)$, using each
probability itself as its utility value. For the same normalized pair
$(u,\pi)$, both models make $B(q)$ indifferent to the sure prize
$c=\pi^{-1}(q)$. For almost every target, $B(q)$ gives the same
probability $q$ of exceeding the target. The sure payoff $c$ exceeds
the target with probability one for a fraction $u(c)$ of targets and
with probability zero for the rest. Thus $G(q)=u(\pi^{-1}(q))$ is the
weight on probability one in the best--worst lottery equivalent to
receiving the fixed probability $q$ of exceeding the target. On the
domain of attainment probabilities, the normalized pair is
$(\mathrm{id},G)$, where $\mathrm{id}(z)=z$. The local index at an
interior benchmark $q$ is
\[
h_q(z)=\frac{1-G(q)}{1-q}(z-q)_+
       -\frac{G(q)}{q}(q-z)_+.
\]
At the endpoints, $h_0(z)=z$ and $h_1(z)=z-1$. The certainty
equivalent $q_P$ of the distribution of $Z_P(T)$ solves
$\E_T h_{q_P}(Z_P(T))=0$. Under TADP, $P$ is therefore indifferent
to $B(q_P)$ and has monetary certainty equivalent $\pi^{-1}(q_P)$.

On the domain of finite monetary lotteries, TADP satisfies
betweenness for mixtures of the original monetary lotteries exactly
when it is EU
\citep[Section~6.5]{OzbekTADP2026}. Thus TADP and LDDP share exactly the
EU preferences on this domain.

Cautious probability weighting (CPW) \citep{OzbekCPW2026} uses a nonempty
family of continuous, strictly increasing probability weighting
functions $w$ with
$w(0)=0$ and $w(1)=1$. Each assessment gives the best--worst probability
equivalent $w^{-1}(\E_T w(Z_P(T)))$ for $P$, and CPW takes their infimum.
It is therefore a lower envelope of EU certainty equivalents on
lotteries over probabilities of exceeding the target. On the domain of
finite monetary lotteries, CPW satisfies betweenness for mixtures
of the original monetary lotteries exactly when it is EU
\citep[Section~5.5]{OzbekCPW2026}. Thus CPW and LDDP also share exactly
the EU preferences on this domain.

Using the same normalized pair $(u,\pi)$ links the lower envelope on
lotteries over probabilities of exceeding a target to the upper
envelope of EU certainty equivalents for monetary lotteries in
\cref{cor:upper-envelope}. For an interior $c$, the slopes of $h_q$
below and above $q=\pi(c)$ satisfy
\begin{equation}
L_{Z}(q)=\frac{G(q)}{q}=\frac{1}{L(c)},\qquad
R_{Z}(q)=\frac{1-G(q)}{1-q}=\frac{1}{R(c)}.
\label{eq:attainment-slopes}
\end{equation}

For a TADP preference specified by a normalized pair $(u,\pi)$,
its \emph{associated LDDP preference} is the LDDP preference on lotteries represented by the same pair $(u,\pi)$.
For each lottery $P$, its certainty equivalent solves \eqref{eq:ce},
with the local index in \eqref{eq:centered} applied to the prizes of $P$.

\begin{corollary}\label{cor:attainment-envelope}
For a common normalized pair $(u,\pi)$, the TADP preference admits a
CPW representation if and only if the associated LDDP
preference admits an upper envelope of EU certainty equivalents.
\end{corollary}

\Needspace{9\baselineskip}
\section{Conclusion}

Cross-benchmark substitution characterizes when betweenness preferences use
a common utility scale and allow the weight on shortfalls to vary with the
certainty equivalent. The normalized utility index and the best--worst
probability-equivalent function $\pi$ are unique, and binary choices
identify both.

The insurance calibration with fixed payoffs in the claim and no-claim states shows
how a single function $\beta$ of the certainty equivalent can reproduce
three published claim weights. The claim probability and the certainty
equivalent vary together in that calibration. The two choice comparisons vary the certainty equivalent and the
probability of disappointment separately. A ranking reversal at a fixed
probability of disappointment rules out a multiplier that depends only
on that probability within the specification of \cref{sec:application}.
Within LDDP, the direction of the reversal reveals how the multiplier
changes across the two benchmarks. At a fixed certainty equivalent,
LDDP predicts that binary indifferences recover the same multiplier
across different probabilities of disappointment, equal to the
multiplier implied by the independently elicited $u$ and $\pi$.
Agreement is also consistent with a probability-dependent multiplier
that takes this value at the sampled probabilities.

\appendix
\stepcounter{section}
\Needspace{6\baselineskip}
\section*{Appendix}
\addcontentsline{toc}{section}{Appendix}

\begingroup
\setlength{\parskip}{0.45em}

\begin{proof}[Proof of \Cref{lem:certainty-equivalents}]
Sure prizes are strictly ordered by their amounts, and the endpoint prizes bound every lottery. For any lottery $P$, the sets of sure prizes weakly above and weakly below $P$ are nonempty and closed by continuity. They cover the connected interval $I$ by completeness and hence meet. Strict ordering of sure prizes means that the intersection contains a unique payoff, $C(P)$.

If a subsequence of $C(P_n)$ converges to a limit above $C(P)$ for $P_n\to P$, a sure prize strictly between the two values separates $P_n$ from $P$ for all sufficiently large indices of that subsequence. Closedness of its upper contour set gives a contradiction. A limit below $C(P)$ is ruled out by the lower contour set. Compactness of $I$ therefore gives $C(P_n)\to C(P)$.

The map $t\mapsto C(B(t))$ is continuous because $B(t)$ varies continuously in the weak topology. Stochastic dominance makes it strictly increasing, and its endpoint values are $a$ and $b$. Its continuous inverse is the function $\pi$ defined by the indifference in \eqref{eq:best-worst}.
\end{proof}

\begin{proof}[Proof of \Cref{thm:representation}]
\leavevmode\par

\noindent\phantomsection\label{app:local}%
\emph{Step 1. The local index at a benchmark.}\enspace
Fix an interior $c$ and choose $\epsilon\in(0,\min\{\pi(c),1-\pi(c)\})$. For any $P$, there is a unique $r_c(P)\in(0,1)$ such that
\begin{equation}
\epsilon P+(1-\epsilon)B(r_c(P))\sim\delta_c. \label{eq:local-calibration}
\end{equation}
At $r=0$ the mixture is weakly dominated by $B(\epsilon)\prec\delta_c$. At $r=1$ it weakly dominates $B(1-\epsilon)\succ\delta_c$. Stochastic dominance orders the mixtures strictly as $r$ increases, and continuity gives an $r$ satisfying \eqref{eq:local-calibration}.

Betweenness, applied to the mixtures in \eqref{eq:local-calibration} for two lotteries $P,Q$, makes their convex combination indifferent to $\delta_c$. Since the map $r\mapsto B(r)$ is affine and the probability solving \eqref{eq:local-calibration} is unique for each lottery, $r_c$ is affine in the lottery. Also,
\(
r_c(B(t))=\frac{\pi(c)-\epsilon t}{1-\epsilon}\) and
\(r_c(\delta_c)=\pi(c).
\)
The first equality follows by combining two best--worst lotteries. The second follows by mixing two lotteries indifferent to $c$. Define
\(
g_c(x)=\frac{1-\epsilon}{\epsilon}\bigl(\pi(c)-r_c(\delta_x)\bigr).
\)
It satisfies $g_c(a)=-\pi(c)$, $g_c(b)=1-\pi(c)$ and $g_c(c)=0$. Its strict increase follows from stochastic dominance in \eqref{eq:local-calibration}. If $x_n\to x$, any convergent subsequence of $r_c(\delta_{x_n})$ has a limit satisfying \eqref{eq:local-calibration} for $P=\delta_x$. Uniqueness and compactness of $[0,1]$ give continuity of $g_c$.

Since $r_c$ is affine in the lottery, $\E_Pg_c(X)$ has the sign of
$\pi(c)-r_c(P)$. At a fixed
$P$, this is the sign of the comparison between
$\epsilon P+(1-\epsilon)B(\pi(c))$ and $\delta_c$. Since
$B(\pi(c))\sim\delta_c$, betweenness gives the same sign for the
comparison between $P$ and $\delta_c$. Thus
$P\succeq\delta_c$ if and only if $\E_Pg_c(X)\ge0$, with zero
expected index exactly when $P\sim\delta_c$.

The local index is uniquely determined under the normalizations
$g_c(c)=0$ and $g_c(b)-g_c(a)=1$. The indifference
$B(\pi(c))\sim\delta_c$ determines the endpoint values. For a prize
strictly above $c$, a binary mixture of that prize with $a$ can be
made indifferent to $\delta_c$. The condition that its expected index
equals zero determines the index value of that prize. The
corresponding mixture with $b$ determines the index value of any prize
strictly below $c$.

\Needspace{6\baselineskip}
\medskip
\noindent\emph{Step 2. Recovering a common utility scale.}\enspace
First derive the binary substitution condition in \cref{sec:axioms}. Take
$a<c<x<y<z<d<b$ and $Q=(1-\eta)\delta_x+\eta\delta_z$ with $\eta\in(0,1)$.
Suppose $\alpha Q+(1-\alpha)\delta_a$ and
$\alpha\delta_y+(1-\alpha)\delta_a$ are both indifferent to $\delta_c$,
and $\gamma Q+(1-\gamma)\delta_b$ is indifferent to $\delta_d$, with
$\alpha,\gamma\in(0,1)$.
The prizes of $Q$ and $\delta_y$ lie in $(c,d)$. Thus \cref{ax:substitution}
with reference component $Q$ and replacement $\delta_y$ gives
\[
\gamma\delta_y+(1-\gamma)\delta_b\succeq\delta_d.
\]
If this comparison were strict, continuity and $y<d$ would give a
$\gamma'\in(\gamma,1)$ with
$\gamma'\delta_y+(1-\gamma')\delta_b\sim\delta_d$.
At that weight the mixture of $Q$ with $\delta_b$ is strictly below
$\delta_d$ by stochastic dominance. Apply \cref{ax:substitution} with
reference component $\delta_y$ and replacement $Q$. Indifference at
$c$ implies that $\gamma' Q+(1-\gamma')\delta_b\succeq\delta_d$, a
contradiction. Hence the substitution preserves indifference at $d$.

Now fix $a<c<d<b$. For $c<x<y<z<d$, choose
\[
\eta=\frac{g_c(y)-g_c(x)}{g_c(z)-g_c(x)}
      \in(0,1)\] and \(Q=(1-\eta)\delta_x+\eta\delta_z.
\)
At $c$, the expected index of $Q$ equals that of $\delta_y$ and is
positive. The same weight on $a$ makes both mixtures indifferent to
$\delta_c$. At $d$, the expected index of $Q$ is negative. We can
choose the weight on $Q$ so that its mixture with $\delta_b$ is
indifferent to $\delta_d$. Binary substitution implies that replacing
$Q$ by $\delta_y$ at that weight preserves indifference to $\delta_d$.
The expected index equals zero for both mixtures. Subtracting the
common term gives
\[
(1-\eta)g_d(x)+\eta g_d(z)=g_d(y).
\]
The interpolation weights on every such triple are therefore the same for $g_c$ and $g_d$. Letting $x$ decrease to $c$ and $z$ increase to $d$ shows that
\begin{equation}
\frac{g_c(y)-g_c(c)}{g_c(d)-g_c(c)}
=\frac{g_d(y)-g_d(c)}{g_d(d)-g_d(c)}
\qquad (c\le y\le d). \label{eq:affine-middle}
\end{equation}
Hence each index is a positive affine transformation of the other on
$[c,d]$.

To compare the indices on an interval inside $(a,c]$, choose a third benchmark $e$ strictly below that interval and above $a$. By \eqref{eq:affine-middle}, $g_e$ is a positive affine transformation of $g_c$ on $[e,c]$ and
of $g_d$ on $[e,d]$. On the interval, each of $g_c$ and $g_d$ is
therefore a positive affine transformation of the other. The slope
and intercept agree on overlapping intervals of positive length because the indices are strictly increasing. Continuity extends the relation to $[a,c]$. For an interval inside $[d,b)$, choose $e$ above the interval and below $b$, and apply the same argument to $[c,e]$ and $[d,e]$. This extends the relation to $[d,b]$.

Fix interior benchmarks $\ell<h$. Take $g_h$ on $[a,h]$ and a positive affine transform of $g_\ell$ on $[\ell,b]$ that agrees with $g_h$ on $[\ell,h]$. The resulting index on $I$ is continuous and strictly increasing. Normalize it at $a,b$ to obtain $u$.

For any interior $c$, the restriction of $g_c$ to each side of $c$ is affine in $u$. To see this, intersect the side in question with each of the two intervals used to construct $u$. Within either interval, the prizes lie on one side of both $c$ and the benchmark used to define $u$ there. The preceding affine relations apply. When both pieces of a side have positive length, their overlap has positive length, and strict increase makes the affine coefficients agree. The endpoint values and $g_c(c)=0$ give the slopes in \eqref{eq:slopes}, so $g_c=\phi_c$ with $\phi_c$ as in \eqref{eq:centered}. Any common scale producing the local indices must be a positive affine
transformation of $g_h$ on $[a,h]$ and of $g_\ell$ on $[\ell,b]$. Agreement on the overlap and the normalization at $a,b$ give uniqueness.

\noindent\phantomsection\label{app:representation-converse}%
\emph{Step 3. The converse and the extension to general distributions.}\enspace
Start from strictly increasing continuous $u,\pi$ with the stated normalization. Write \eqref{eq:centered} as
\begin{equation}
\phi_c(x)=(1-\pi(c))\frac{(u(x)-u(c))_+}{1-u(c)}
             -\pi(c)\frac{(u(c)-u(x))_+}{u(c)}. \label{eq:normalized-gaps}
\end{equation}
The gain as a share of the maximum possible gain is nonincreasing
in $c$, and the shortfall as a share of the maximum possible shortfall
is nondecreasing in $c$. For every fixed $x$, strict monotonicity of
the weights makes the index strictly decreasing in the interior
benchmark. In particular, if $c<d$ and $c\le x\le d$, then $\phi_c(x)\ge 0\ge\phi_d(x)$, with at least one strict inequality.

The index is jointly continuous in $(c,x)$, including the endpoints.
As $c$ tends to $a$, the share of the maximum shortfall is bounded by
one and its weight tends to zero. The gain term extends continuously
with value $u(x)$. As $c$ tends to $b$, the share of the maximum gain
is bounded by one and its weight tends to zero. The remaining term
extends with value $u(x)-1$. The endpoint limits and the strict
decrease on the interior give strict decrease on all of $I$. Since
$\E_P\phi_a(X)\ge0$ and $\E_P\phi_b(X)\le0$, the expected value of
the index equals zero at a unique $c$. The sign of the expected
index gives \eqref{eq:benchmark}.

For every $c$, the index is strictly increasing in $x$. If one
lottery strictly stochastically dominates another, it has a higher
expected index at the certainty equivalent of the dominated lottery
and is therefore strictly preferred. To establish betweenness, evaluate the expected index at
the certainty equivalents of the two lotteries. At each benchmark,
the expected index of the mixture is the weighted average of the
two lotteries' expected index values. If the certainty equivalents
differ, the mixture has a positive expected index value at the lower
one and a negative value at the higher one. If they coincide, the
expected index of the mixture equals zero at that common benchmark.

To verify \cref{ax:substitution}, take $P,Q,c,d,x,y,\alpha,\gamma$ as in
the axiom. For an interior benchmark $k\in\{c,d\}$, set $s_k=R(k)$ if
all prizes in the combined support of $P$ and $Q$ are at or above $k$.
In the remaining case the support restriction puts all prizes at or
below $k$, and we set $s_k=L(k)$. If $k$ is an endpoint, set $s_k=1$.
Thus $\phi_k(z)=s_k(u(z)-u(k))$ for every prize $z$ in the combined
support. The expected value of the index for each mixture with $Q$
equals zero at its benchmark. When $Q$ is replaced by $P$, the sure
component makes the same contribution to both expected index values
at that benchmark. The constant term $-s_k u(k)$ also cancels when
we subtract the expected index values of $P$ and $Q$. The expected
index values for the mixtures with $P$ are therefore
\[
\alpha s_c\bigl(\E_Pu(X)-\E_Qu(X)\bigr)
\qquad\text{and}\qquad
\gamma s_d\bigl(\E_Pu(X)-\E_Qu(X)\bigr).
\]
The two expected index values have the same sign, so \eqref{eq:benchmark} yields the
comparison required by \cref{ax:substitution}. Under
\crefrange{ax:order}{ax:between}, Step~2 derives the binary substitution
condition from \cref{ax:substitution}. It also constructs the representation
from the binary condition, which therefore implies \cref{ax:substitution}
by the verification above.

For weak convergence $P_n\to P$ and any $c_n\to c$, joint continuity on $I\times I$ gives uniform convergence of $\phi_{c_n}$ to $\phi_c$. Consequently $\E_{P_n}\phi_{c_n}(X)\to\E_P\phi_c(X)$. The limit of any convergent subsequence of $C(P_n)$ therefore solves
the equation for the certainty equivalent of $P$ and equals $C(P)$. This gives continuity and completes the proof of \cref{thm:representation}. The same argument works for all Borel probability measures on $I$, for which the equation for the certainty equivalent remains well defined. Finitely supported lotteries are weakly dense, so the certainty-equivalent functional is the unique weakly continuous extension to this larger domain.
\end{proof}

\begin{proof}[Proof of \Cref{prop:elicitation}]
For an interior $c$, \eqref{eq:centered} gives
\(
\E_{B(t)}\phi_c(X)=-(1-t)\pi(c)+t(1-\pi(c))=t-\pi(c).
\)
By \eqref{eq:ce}, $B(t)\sim\delta_c$ exactly when this expected value
is zero.
The indifference in \eqref{eq:best-worst} therefore identifies $\pi(c)$. The
endpoint values $\pi(a)=0$ and $\pi(b)=1$ follow from the normalization.

In each of the two sets of indifferences involving binary lotteries,
the benchmark
lies strictly between the two prizes. Continuity and strict stochastic
dominance therefore give a unique probability in $(0,1)$ that yields
indifference. The indifferences involving best--worst lotteries supply
the cases $x=b$ for $t_\ell$ and $x=a$ for $t_h$.

Indifference to a sure payoff means that the expected value of the
local index at that payoff is zero. Using $\phi_\ell(a)=-\pi(\ell)$ and
$\phi_h(b)=1-\pi(h)$, we obtain
\begin{align*}
-(1-t_\ell(x))\pi(\ell)+t_\ell(x)\phi_\ell(x)&=0
    &&(x\in(\ell,b]),\\
(1-t_h(x))\phi_h(x)+t_h(x)(1-\pi(h))&=0
    &&(x\in[a,h)).
\end{align*}
Solving gives
\begin{align}
\phi_\ell(x)&=\pi(\ell)\frac{1-t_\ell(x)}{t_\ell(x)}
    &&(x\in(\ell,b]), \label{eq:elicitation-low}\\
\phi_h(x)&=-(1-\pi(h))\frac{t_h(x)}{1-t_h(x)}
    &&(x\in[a,h)). \label{eq:elicitation-high}
\end{align}

Set $\phi_\ell(\ell)=\phi_h(h)=0$. By \eqref{eq:centered}, the portions
of the two indices recovered by elicitation satisfy
\begin{align*}
\phi_\ell(x)&=R(\ell)\bigl(u(x)-u(\ell)\bigr)
    &&(x\in[\ell,b]),\\
\phi_h(x)&=L(h)\bigl(u(x)-u(h)\bigr)
    &&(x\in[a,h]).
\end{align*}
Both indices are available at $\ell$ and $h$. Normalize each to have
value zero at $\ell$ and value one at $h$ by setting
\begin{align*}
z_\ell(x)&=\frac{\phi_\ell(x)}{\phi_\ell(h)}
    &&(x\in[\ell,b]),\\
z_h(x)&=\frac{\phi_h(x)-\phi_h(\ell)}{-\phi_h(\ell)}
    &&(x\in[a,h]).
\end{align*}
Substitution shows that both expressions equal
\(
\frac{u(x)-u(\ell)}{u(h)-u(\ell)}
\)
on their respective domains. They therefore agree throughout
$[\ell,h]$ and jointly determine a single index $z$ on $I$.

Finally, normalizing this index at $a$ and $b$ gives
\(
u(x)=\frac{z(x)-z(a)}{z(b)-z(a)}.
\)
The two sets of elicited observations determine every term on the right, so the
normalized $u$ is unique.
\end{proof}

\begin{proof}[Proof of \Cref{prop:monotone}]
At $c$, subtract $F_c(P)=0$ from $F_c(Q)=0$ to obtain
\(
t\bigl(u(b)-u(y)\bigr)=(1-t)\lambda(c)\bigl(u(x)-u(a)\bigr).
\)
At $d$, the common prize cancels from the difference in expected
values of the rescaled index:
\begin{align*}
F_d(Q^+)-F_d(P^+)
  &=\alpha(1-t)\lambda(d)\bigl(u(x)-u(a)\bigr)
       -\alpha t\bigl(u(b)-u(y)\bigr)\\
  &=\alpha(1-t)\bigl(u(x)-u(a)\bigr)\bigl(\lambda(d)-\lambda(c)\bigr).
\end{align*}
Since $F_d(P^+)=0$, \eqref{eq:monotone-test} follows.
For feasibility take $t=\pi(c)$, so $P=B(\pi(c))$ and $F_c(P)=0$.
Choose $x$ just above $a$ and solve the first displayed equality for
$y$. Since $u$ is continuous and strictly increasing, this gives a unique
$y$ just below $b$, so we can ensure $x<c<d<y$. The equality makes
$F_c(Q)=F_c(P)=0$, giving $P\sim Q\sim\delta_c$.
Taking $\alpha=(1-\pi(d))/(1-\pi(c))$ then gives
$P^+=B(\pi(d))\sim\delta_d$.
\end{proof}

\begin{proof}[Proof of \Cref{prop:comparison}]
For a binary lottery $P$ over $x,y$ with $C_1(P)=c$, the odds of the
high prize are
\[
\frac{\lambda_1(c)\bigl(u_1(c)-u_1(x)\bigr)}{u_1(y)-u_1(c)}.
\]
Its expected value of the rescaled index under preference 2 at $c$
is nonpositive exactly when \eqref{eq:secant} holds. This proves necessity.

For sufficiency consider $C_1(P)=c\in(a,b)$. If $P=\delta_c$, the conclusion holds. Otherwise, $P$ has prizes on both sides of $c$. Let $M$ be the maximum of the gain ratio on the left of \eqref{eq:secant} over the prizes of $P$ above $c$. Each gain under $u_2$ is at most $M$ times that under $u_1$. For each prize below $c$, the shortfall weighted by $\lambda_2(c)$ is at least $M$ times the shortfall under $u_1$ weighted by $\lambda_1(c)$. Thus the expected value of the rescaled index under preference 2
is at most $M$ times that under preference 1, which is zero. The extreme certainty equivalents arise only for degenerate lotteries. Finally, for a common $u$, \eqref{eq:secant} reduces to $\lambda_2(c)\ge\lambda_1(c)$, equivalent to the comparison of $\pi_i(c)$ by \eqref{eq:lambda}.
\end{proof}

\begin{proof}[Proof of \Cref{prop:diversification}]
Suppose every $\phi_c$ is concave. If $P\succeq_{\mathrm{SOSD}}Q$,
set $c=C(Q)$. The index $\phi_c$ is continuous, increasing, and
concave, so $\E_P\phi_c(X)\ge \E_Q\phi_c(X)=0$. Thus $P\succeq Q$
by \eqref{eq:benchmark}. For diversification, set
$c=\min\{C(X_1),C(X_2)\}$. The expected index is nonnegative for both payoffs at $c$, and
concavity gives
\[
\E\phi_c\bigl(\alpha X_1+(1-\alpha)X_2\bigr)
\ge \alpha\E\phi_c(X_1)+(1-\alpha)\E\phi_c(X_2)\ge0.
\]
Hence the certainty equivalent of the statewise average is at least $c$.

Conversely, suppose $\phi_c$ fails concavity at an interior
benchmark $c$. By continuity, $\phi_c$ fails midpoint concavity.
Choose $x<z$ so that, for $y=(x+z)/2$, the equal-probability
lottery $P$ on $x,z$ has a higher expected value of the local index
at $c$ than $\delta_y$.
There is an endpoint $e\in\{a,b\}$ and a weight $t\in(0,1]$ such that
$M=tP+(1-t)\delta_e$ is indifferent to $\delta_c$. If the expected
index of $P$ at $c$ is nonzero, choose an endpoint whose index value
has the opposite sign. If the expected index is zero, take $t=1$.
The lottery $N=t\delta_y+(1-t)\delta_e$ then has a strictly negative
expected index value at $c$.
Every concave $v$ assigns $N$ at least as much expected utility as $M$
by the midpoint inequality, so $N\succeq_{\mathrm{SOSD}} M$.
Yet $C(N)<c=C(M)$.

On three states with probabilities $t/2,t/2,1-t$, the payoff vectors
$(x,z,e)$ and $(z,x,e)$ both induce $M$. Their equal-weight statewise
average induces $N$. Thus the same comparison violates
diversification. Concavity at all interior benchmarks is therefore
necessary for either property. Concavity at the endpoints follows by
continuity in the benchmark.

Finally, if every $\phi_c$ is concave, then $\phi_a=u$ is concave.
At each interior differentiability point $c$ of this strictly
increasing concave $u$, the derivative $u'(c)$ is positive because
it is at least as large as any secant slope to the right. The left and right
derivatives of $\phi_c$ at $c$ are $L(c)u'(c)$ and $R(c)u'(c)$,
respectively. Concavity implies $L(c)\ge R(c)$, hence $\beta(c)\ge0$.
Such differentiability points are dense, and continuity of $\beta$
gives the inequality at every interior $c$. Conversely, if $u$ is
concave and $\beta(c)\ge0$, then $L(c)\ge R(c)$ at each interior $c$
and
\[
\phi_c(x)=\min\bigl\{L(c)(u(x)-u(c)),\,R(c)(u(x)-u(c))\bigr\}
\]
is the pointwise minimum of two concave functions and hence concave.
The local indices at the endpoints are also concave because $u$ is concave.
\end{proof}

\begin{proof}[Proof of \Cref{prop:small-risk}]
Write $c_\varepsilon=C(P_{w,\varepsilon})
=w+\varepsilon z_\varepsilon$, where $|z_\varepsilon|\le1$. The
equation for the certainty equivalent is
\[
u(w+\varepsilon)-u(c_\varepsilon)
=\lambda(c_\varepsilon)\bigl(u(c_\varepsilon)-u(w-\varepsilon)\bigr).
\]
Differentiability at $w$ gives the expansions
$u(w+\varepsilon)-u(c_\varepsilon)=
u'(w)\varepsilon(1-z_\varepsilon)+o(\varepsilon)$ and
$u(c_\varepsilon)-u(w-\varepsilon)=
u'(w)\varepsilon(1+z_\varepsilon)+o(\varepsilon)$.
Divide by $u'(w)\varepsilon$ and use $\lambda(c_\varepsilon)\to\lambda(w)$.
\end{proof}

\begin{proof}[Proof of \Cref{prop:background-risk}]
Let $M=\max|Z|$ and let $c_\varepsilon$ be the certainty equivalent
of $X+\varepsilon Z$. For small $\varepsilon$, the lotteries of
$X-\varepsilon M$ and $X+\varepsilon M$ bound that of
$X+\varepsilon Z$ by stochastic dominance. Continuity and strict
dominance as $m_\varepsilon$ varies give a unique premium with
$|m_\varepsilon|\le\varepsilon M$. By
\cref{lem:certainty-equivalents}, $c_\varepsilon\to c$.
Since the support of $X$ is finite and each payoff differs from $c$,
for sufficiently small $\varepsilon$ both $X+\varepsilon Z$ and
$X-m_\varepsilon$ lie below $c_\varepsilon$ when $X<c$ and above
$c_\varepsilon$ when $X>c$.

Let $s_\varepsilon(X)$ equal $\lambda(c_\varepsilon)$ if $X<c$ and
one if $X>c$. Both expected values of the rescaled index are zero
at $c_\varepsilon$. Subtracting them using \eqref{eq:score} gives
\[
0=\E\!\left[s_\varepsilon(X)
\bigl(u(X+\varepsilon Z)-u(X-m_\varepsilon)\bigr)\right]
=m_\varepsilon\E[s_\varepsilon(X)u'(X)]+o(\varepsilon).
\]
Independence and $\E Z=0$ eliminate the first-order term in
$\varepsilon Z$. The coefficient of $m_\varepsilon$ converges to a
strictly positive number because $\lambda$ is continuous and positive
at $c$ and all the derivatives at background payoffs are positive.
This gives the claimed limit. Twice continuous differentiability
gives a Taylor remainder of $O(\varepsilon^2)$ since
$|m_\varepsilon|\le\varepsilon M$ and the weights are bounded near
$c$. The premium is then also $O(\varepsilon^2)$.
\end{proof}

\begin{proof}[Proof of \Cref{prop:gul}]
A constant $\beta$ gives Gul's representation and hence satisfies his axiom. Conversely, for every $a<c<d<b$, apply the construction in the proof of
\cref{prop:monotone}, choosing $x>a$ sufficiently close to $a$. As $x$ converges to $a$, $y$ converges to $b$ and $C(Q^+)$ converges to $d$. We can thus arrange that $x<C(Q^+)<y$. Both original lotteries admit elation--disappointment decompositions with probability weight $t$ on the elation component, and all their original prizes stay on their respective sides of the new benchmarks. Applying Weak Independence in both directions gives $P^+\sim Q^+$. By \cref{prop:monotone}, $\beta(c)=\beta(d)$.
\end{proof}

\begin{proof}[Proof of \Cref{rem:symmetry}]
\phantomsection\label{app:gul-symmetry}%
In Gul's Symmetry axiom \citep[Axiom~4]{Gul1991}, take
$P_1,P_2\in\lotteries$ and $\alpha\in(0,1)$. For $i=1,2$, write
\[
P_i^a=\alpha P_i+(1-\alpha)\delta_a,\qquad
P_i^b=\alpha\delta_b+(1-\alpha)P_i.
\]
Suppose $(\alpha,P_i,\delta_a)$ is a decomposition of $P_i^a$ and
$(\alpha,\delta_b,P_i)$ is a decomposition of $P_i^b$ for both $i$.
Symmetry requires
\[
P_1^a\succeq P_2^a\quad\Longleftrightarrow\quad P_1^b\succeq P_2^b.
\]

For an LDDP preference, set $m_i=u^{-1}(\E_{P_i}u(X))$ for $i=1,2$.
Consider either $P_i^a$ or $P_i^b$ and let $c$ be its certainty
equivalent. The decomposition required by Symmetry places all prizes
of $P_i$ at or below $c$ or all at or above $c$. The payoff $m_i$
lies on the same side of $c$.
Since $\phi_c$ is affine in $u$ on that side and
$u(m_i)=\E_{P_i}u(X)$, replacing $P_i$ by $\delta_{m_i}$ preserves
the expected value of the index at zero. The modified mixture therefore has
the same certainty equivalent $c$ as the original mixture.

Within each pair of modified mixtures, the probability weights and the
endpoint prize are the same. By stochastic dominance, the mixture with
$\delta_{m_1}$ is weakly preferred to the one with $\delta_{m_2}$
exactly when $m_1\ge m_2$. Hence $P_1^a\succeq P_2^a$ if and only if
$P_1^b\succeq P_2^b$.

The local index $\psi_c$ in \cref{rem:symmetry} is strictly increasing in $x$ and strictly decreasing in $c$. For an elation--disappointment decomposition $(s,G,S)$ of $P$, set $m=s\E_G X+(1-s)\E_S X^2$. The original certainty equivalent $c$ satisfies $m=sc+(1-s)c^2$. If a mixture with a sure payoff $w$ preserves the two components on their respective sides, its certainty equivalent $c'$ satisfies
\[
m=sc'+(1-s)c'^2-\frac{1-\alpha}{\alpha}\psi_{c'}(w),
\]
where $\alpha>0$ is the weight on the original lottery. At fixed $s,\alpha,w$, both right sides increase strictly with their respective certainty equivalents. Hence the ordering by $m$ is preserved, as Weak Independence requires. At $\alpha=0$ the two mixtures are identical.

For Symmetry, take $\alpha=1/2$ and $P_2=\delta_y$ for $0<y<1$. Let $c=C(P_2^a)$ and $d_0=C(P_2^b)$, so $0<c<y<d_0<1$. Let $P_1$ assign equal probabilities to $x=y-\varepsilon$ and $z=y+\varepsilon$, with $\varepsilon>0$ small enough that $c<x<z<d_0$. Both prizes are elations at $c$ and have mean $y$, so $C(P_1^a)=c$ and $P_1^a\sim P_2^a$. Both prizes are disappointments at $d_0$. Since $\E_{P_1}X^2>y^2$, the expected value of the local index for $P_1^b$ at $d_0$ is positive, so $C(P_1^b)>d_0$ and $P_1^b\succ P_2^b$. The four decompositions required by Symmetry are valid, and the rankings differ.

For \cref{ax:substitution}, let $P_1$ be the reference component and
$P_2$ the replacement. The reference mixtures have certainty equivalents
$c$ and $d=C(P_1^b)$, respectively. The combined support of $P_1$ and $P_2$
lies in $(c,d)$.
After substitution, $P_2^a\sim\delta_c$ and $P_2^b\prec\delta_d$,
violating the required equivalence.
\end{proof}

\begin{proof}[Proof of \Cref{prop:gul-extensions}]
\emph{Part (i).}
Suppose the representations agree and $0<\delta<1$. At each interior $c$
the Routledge--Zin local index equals zero at the benchmark, and
its expected value is zero exactly for lotteries indifferent to
$\delta_c$. Divide the index by the
difference between its values at $b$ and $a$. The resulting index
equals $\phi_c$ by the local uniqueness argument in \hyperref[app:local]{Step~1} of the proof of \cref{thm:representation}.

Fix $c$ and choose an interior $c_0<c$. For $x\ge c_0$, the
Routledge--Zin index at $c_0$ is $v(x)-v(c_0)$ since $\delta c_0<c_0$.
Since this index is proportional to $\phi_{c_0}$, $v$ is a positive
affine transformation of $u$ on $[c_0,b]$. In a neighborhood of $c$
above $\max\{c_0,\delta c\}$,
the local index at $c$ is $v(x)-v(c)$ and thus has a common slope in $u$
on both sides of $c$. Proportionality to $\phi_c$ gives $L(c)=R(c)$.
This holds for every interior $c$, so $\pi=u$. Every EU preference is
obtained with $\theta=0$. At $\delta=1$, the local index reduces directly to Gul's with $\beta=\theta$.

\emph{Part (ii).}
For a binary lottery on $x<y$ with high-prize probability $t\in(0,1)$
and certainty equivalent $c$, Nehring's index, which raises utility gains and shortfalls to the power $r$, gives
\[
\frac{v(c)-v(x)}{v(y)-v(c)}
=\left(\frac{t}{\rho(1-t)}\right)^{1/r}.
\]

The left-hand side is the odds of the weight on $v(y)$ when $v(c)$
is written as a weighted average of $v(x)$ and $v(y)$. Since these odds
depend only on $t$, Nehring's two-parameter model has an RDU representation on
binary lotteries with prize index $v$ and weight
\[
W(t)=\frac{t^{1/r}}{t^{1/r}+[\rho(1-t)]^{1/r}}.
\]
By \cref{prop:rdu}, agreement with this representation on all binary
lotteries, including sure prizes, implies that $v$ is a positive affine
transformation of $u$, $\lambda$ is constant, and $W(t)/(1-W(t))$ equals
$t/[\lambda(1-t)]$ for every $t\in(0,1)$. Equating the exponent
and coefficient of $t/(1-t)$ gives $r=1$ and $\rho=\lambda$. At
these parameters the representations agree on every lottery.

For the implication for Lorenz expected utility, its certainty equivalents
are weakly continuous on the space of distributions over the prize
interval. Agreement on finite lotteries therefore extends to that space
by \hyperref[app:representation-converse]{Step~3} of the proof of
\cref{thm:representation}. The extension preserves betweenness because the expected index
is affine in the lottery at a fixed benchmark.
\citet[Theorem~5]{GulPesendorfer2023Lorenz} then gives the two-parameter
representation. The converse follows because the two-parameter class
is contained in Lorenz expected utility.
\end{proof}

\begin{proof}[Proof of \Cref{prop:cautious}]
Suppose $C$ is a lower envelope of EU certainty equivalents. If
$C(P)\ge c$, then $\E_P v(X)\ge v(c)$ for every representing index $v$.
Mixing both lotteries with $Q$ preserves the comparison for each $v$.
Taking the lower envelope gives \eqref{eq:nci}.

Suppose NCI holds. Fix interior $c,d$ and take $P=B(\pi(c))\sim\delta_c$.
Choose $\alpha\in(0,\min\{\pi(d),1-\pi(d)\})$. Choose the best-prize probability by
\eqref{eq:local-calibration} with benchmark $d$, fixed lottery $\delta_c$,
and weight $\epsilon=\alpha$. This gives
$Q=B(r_d(\delta_c))$ with $\alpha\delta_c+(1-\alpha)Q\sim\delta_d$.
By NCI, $\alpha P+(1-\alpha)Q\succeq\delta_d$. Subtracting the
two expected index values at $d$ and dividing by $\alpha$ gives
\begin{equation}
\pi(c)-\pi(d)=\E_{B(\pi(c))}\phi_d(X)\ge\phi_d(c). \label{eq:chord-inequality}
\end{equation}
For $c<d$, the inequality reads $\pi(c)\ge L(d)u(c)$, or $L(c)\ge L(d)$. For $c>d$, it reads $1-\pi(c)\le R(d)(1-u(c))$, or $R(c)\le R(d)$. Thus both slopes are nonincreasing.

Conversely, suppose the two slopes are nonincreasing. These inequalities give \eqref{eq:chord-inequality}, and the endpoint limits imply $L(d)\ge1\ge R(d)$. Hence $\phi_d$ is concave as a function of $u(x)$ for each $d$. We show for any $P$ with $C(P)=c$ that
\begin{equation}
\E_P\phi_d(X)\ge\phi_d(c) \qquad (d\in I). \label{eq:cautious-bound}
\end{equation}
First consider interior $c<d$ and define
\(
T(x)=\phi_d(x)-\phi_d(c)-\frac{L(d)}{L(c)}\phi_c(x).
\)
$T(x)=0$ for $x\le c$. On $[c,b]$ it is concave in $u(x)$ because $\phi_d$ is concave in that coordinate and $\phi_c$ is affine there. Taking its expectation under $B(\pi(c))$ gives $\pi(c)T(b)\ge0$ by \eqref{eq:chord-inequality} and the fact that the lottery has expected index value zero at $c$. Thus $T$ is nonnegative at both $c$ and $b$, and hence on $[c,b]$. Taking its expectation under $P$ and using $\E_P\phi_c(X)=0$ gives \eqref{eq:cautious-bound}.

If $c>d$ are interior, use
\(
T(x)=\phi_d(x)-\phi_d(c)-\frac{R(d)}{R(c)}\phi_c(x).
\)
Here $T(x)=0$ for $x\ge c$, and $T$ is concave in $u(x)$ on $[a,c]$. Its expectation under $B(\pi(c))$ gives $(1-\pi(c))T(a)\ge0$. Concavity again gives $T\ge0$ everywhere and hence \eqref{eq:cautious-bound}. When $c=d$, the inequality is equality. The endpoint cases for $d$ follow by continuity. The endpoint cases for $c$ arise only for degenerate $P$ and satisfy equality for every $d$.

Because $\phi_d$ is strictly increasing, \eqref{eq:cautious-bound} means that the EU certainty equivalent using $\phi_d$ is at least $c$. The EU certainty equivalent computed using $\phi_c$ equals $c$. Thus \eqref{eq:cautious} gives a cautious expected utility representation.

The slope condition implies $L(c)\ge 1\ge R(c)$. In fact, $L(c)\to 1$ as $c\uparrow b$ and $R(c)\to 1$ as $c\downarrow a$. Thus every cautious preference in this class has $\beta(c)\ge 0$. For a constant $\beta$, this is sufficient because $R(c)=1/(1+\beta u(c))$ and $L(c)=(1+\beta)R(c)$.
\end{proof}

\begin{proof}[Proof of \Cref{cor:upper-envelope}]
Let $T(x)=a+b-x$, let $TP$ be the distribution of $T(X)$ for $X\sim P$,
and set $\widehat C(P)=T(C(TP))$. The reflected and reversed preference
has the primitives
\[
\widehat u(x)=1-u(T(x)),\qquad
\widehat\pi(c)=1-\pi(T(c)).
\]
Indeed, $\widehat\phi_c(x)=-\phi_{T(c)}(T(x))$. Its slopes are
$\widehat L(c)=R(T(c))$ and $\widehat R(c)=L(T(c))$, which are both
nonincreasing exactly when $L$ and $R$ are both nondecreasing.

Since $T$ reverses the order of certainty equivalents, \eqref{eq:pci}
for the original preference is equivalent to \eqref{eq:nci} for the
reflected and reversed preference. Also, for any continuous, strictly
increasing $v$,
\[
T\bigl(C_v^{\mathrm{EU}}(TP)\bigr)=C_{-v\circ T}^{\mathrm{EU}}(P).
\]
Thus a lower envelope for $\widehat C$ corresponds to an upper envelope
for $C$, and vice versa. Applying \cref{prop:cautious} to $\widehat C$
gives the equivalence. At $TP$, the minimizing index is
$\widehat\phi_{\widehat C(TP)}$. Its reflected index is
$\phi_{T(\widehat C(TP))}=\phi_{C(P)}$, which attains the maximum.
\end{proof}

\begin{proof}[Proof of \Cref{prop:rdu}]
With constant $\lambda$, solving the equation for the certainty equivalent of a binary lottery gives \eqref{eq:rdu-weight} with prize index $u$. To prove the converse, suppose an RDU representation agrees on all binary lotteries. Define $g=v\circ u^{-1}$ and, for $z>0$, set
\[
H(z)=\frac{W(z/(1+z))}{1-W(z/(1+z))}.
\]
Both $g$ and $H$ are continuous and strictly increasing, and $H$ is positive. Fix $c\in(a,b)$ and let $s=u(c)$. Take two prizes with utilities $s-\ell$ and $s+G$, where
$\ell\in(0,s)$ is the utility shortfall and $G\in(0,1-s)$ is the utility gain. The odds of the high prize for indifference to $c$ are $\lambda(c)\ell/G$. Expressing this indifference in the RDU representation yields
\begin{equation}
H\bigl(\lambda(c)\ell/G\bigr)=
\frac{g(s)-g(s-\ell)}{g(s+G)-g(s)}. \label{eq:rdu-gaps}
\end{equation}

For every $k>0$ the ratio $H(kz)/H(z)$ is independent of $z>0$. To see this for any $z_1,z_2>0$, choose $G>0$ small enough that $G$ and $G/k$ are admissible utility gains and that
$\ell_j=z_jG/\lambda(c)$ for $j=1,2$ are admissible utility shortfalls. Use \eqref{eq:rdu-gaps} at $G/k$ and $G$ for each $\ell_j$ and divide. The right side depends only on $s,G,k$. Taking $z=1$ then gives $H(kz)=H(k)H(z)/H(1)$ for all $k,z>0$. Its continuous, strictly increasing solutions are $H(z)=Kz^\eta$ for $K>0$ and $\eta>0$, by taking logarithms on the log-odds scale.

For each fixed $s$, holding $\ell$ fixed in \eqref{eq:rdu-gaps} now gives $g(s+G)-g(s)=M_sG^\eta$ for all admissible gains $G$, with $M_s>0$. Fix $s_0<s$ in $(0,1)$.
The formula for increments above $s_0$ implies that $g$ has a finite,
strictly positive derivative at $s$. The formula for increments above
$s$ therefore requires $\eta=1$. It follows that $g$ is affine on each interval $(s,1)$, and the overlap of these intervals makes it affine on $[0,1]$. Substituting into \eqref{eq:rdu-gaps} gives $K\lambda(c)=1$ at every $c$. This proves the binary result, including uniqueness of the distortion and affine equivalence of the prize indices.

For agreement on all finite lotteries, the binary result lets us take the common $\lambda$ and the normalized RDU prize index $u$. Let $c=C(B(1/2))$, so $u(c)=1/(1+\lambda)$. By betweenness,
\(
\tfrac12 B(1/2)+\tfrac12\delta_c\sim\delta_c.
\)
The three prizes have probabilities $1/4,1/2,1/4$. Subtracting $u(c)$ from the RDU value of the mixture gives
\[
u(c)W(3/4)+(1-u(c))W(1/4)-u(c)
=\frac{2\lambda(1-\lambda)}
        {(1+\lambda)(3+\lambda)(1+3\lambda)}.
\]
Indifference requires the expression to be zero, so $\lambda=1$. EU is RDU with the identity distortion.
\end{proof}

\begin{proof}[Proof of \Cref{prop:ara}]
Suppose BLI in \eqref{eq:bli} holds. Fix interior benchmarks $c,d$ and lotteries $P,Q$. For small enough $\alpha>0$, there exist $t_c,t_d$ with
\[
\alpha Q+(1-\alpha)B(t_c)\sim\delta_c,\qquad
\alpha Q+(1-\alpha)B(t_d)\sim\delta_d.
\]
Indeed, as $\alpha$ tends to zero, the mixtures with $B(0)$ and $B(1)$ approach the respective endpoint lotteries. Each mixture of $Q$ is indifferent to its sure benchmark. Using
\eqref{eq:benchmark} and subtracting the expected index of that mixture
at the benchmark, BLI gives
\[
\E_P\phi_c(X)\ge \E_Q\phi_c(X)
\quad\Longleftrightarrow\quad
\E_P\phi_d(X)\ge \E_Q\phi_d(X).
\]
Thus the normalized indices $\phi_c+\pi(c)$ and $\phi_d+\pi(d)$ give the same EU ordering. They are equal pointwise, since each index at $x$ equals the probability $t$ for which $B(t)\sim\delta_x$ under their common EU ordering. Taking $d\downarrow a$ gives $\phi_c(x)+\pi(c)=u(x)$. Evaluate at $x=c$ to obtain $\pi(c)=u(c)$. Conversely, EU satisfies BLI and has an adaptive risk assessments representation with a single available index.
\end{proof}

\begin{proof}[Proof of \Cref{prop:weighted-quadratic}]
If $\beta$ is nonzero at any interior $c$, continuity gives three
distinct interior levels $c_1<c_2<c_3$ with $\beta(c_i)\ne 0$. Restrict
attention to the simplex on the five prizes $S=\{a,c_1,c_2,c_3,b\}$.
Write $p(a)=1-\sum_{x\in S\setminus\{a\}}p(x)$. In the remaining
probability coordinates, the indifference set at $c_i$ is given by
\(
\sum_{x\in S\setminus\{a\}}p(x)
\bigl(\phi_{c_i}(x)-\phi_{c_i}(a)\bigr)=-\phi_{c_i}(a).
\)
Its normal vector has entries $\phi_{c_i}(x)-\phi_{c_i}(a)$ for
$x\in S\setminus\{a\}$.

Each indifference set contains a point in the relative interior of
the simplex. Start with $B(\pi(c_i))$ and assign a small positive
probability to each intermediate prize. Adjust the probabilities at
$a$ and $b$ so that the expected value of the index remains zero and
the probabilities sum to one. For sufficiently small adjustments,
both endpoint probabilities remain positive.

The three normal vectors are linearly independent. If a linear
combination of them is zero, the same combination of the local
indices is constant on $S$. As a function of $u(x)$, that combination
is affine between consecutive values in $u(S)$ and hence constant
throughout $[0,1]$. At $u(c_i)$, only the $i$th index changes slope.
Its coefficient must therefore be zero, for each $i$.

Under weighted utility, the indifference set at $c_i$ is given by
\(
\sum_{x\in S}p(x)w(x)\bigl(v(x)-v(c_i)\bigr)=0.
\)
Eliminating $p(a)$ as above, its normal vector has entries
\[
\bigl(w(x)v(x)-w(a)v(a)\bigr)
-v(c_i)\bigl(w(x)-w(a)\bigr),
\qquad x\in S\setminus\{a\}.
\]
Thus all three weighted-utility normals lie in the span of two
vectors. Since each indifference set meets the relative interior of
the simplex, agreement requires corresponding normals to be
proportional. This contradicts the linear independence of the three
LDDP normals.

For quadratic utility, write the representing polynomial in the
remaining probability coordinates and let $q_2$ be its homogeneous
quadratic part. For each $i$, choose a point $p_i$ in the indifference
set at $c_i$ and in the relative interior of the simplex. For any
direction $h$ tangent to the indifference hyperplane, $p_i+th$ stays
in that set for sufficiently small $t$. The polynomial is therefore
constant along this segment. Its coefficient on $t^2$ is $q_2(h)$,
so $q_2(h)=0$ for every $h$ in the tangent hyperplane through the origin.

A homogeneous quadratic polynomial that is zero at every point of a
linear hyperplane is divisible by the linear form defining that hyperplane,
as can be seen by taking the form as the first coordinate. The three
tangent hyperplanes are distinct, so their three linear forms are
pairwise non-proportional. Divisibility by all three forces $q_2=0$.
The representing polynomial is then affine on the simplex.
It is nonconstant because it represents strict preference for the
best sure prize over the worst. Its indifference hyperplanes
therefore have parallel normals. This contradicts the independence
of the three LDDP normals.

Hence either representation requires $\beta(c)=0$ throughout
$(a,b)$. EU is weighted utility with constant $w$ and quadratic
utility with kernel $(u(x)+u(y))/2$.
\end{proof}

\begin{proof}[Proof of \Cref{cor:attainment-envelope}]
By \citet[Section~5.3]{OzbekCPW2026}, TADP admits a CPW representation
exactly when both slopes of $h_q$ are nonincreasing in $q$. The
necessity argument in that result identifies the normalized monetary
utility index of any CPW representation with the TADP index $u$, so
the condition applies on the attainment-probability domain constructed
from $u$. Since $q=\pi(c)$ is strictly increasing in $c$ and both
slopes are positive,
\eqref{eq:attainment-slopes} makes this equivalent to $L$ and $R$ being
nondecreasing in $c$. \Cref{cor:upper-envelope} gives the equivalence
with the upper envelope of EU certainty equivalents for monetary lotteries.
\end{proof}

\noindent\textbf{Calculations for \Cref{tab:reversal}.}\enspace
With $u(x)=x/100$ and relative weight $\lambda(c)$ on shortfalls, the
equation for the certainty equivalent can be written in pounds as
\[
c=\frac{\E_P[X\1_{\{X\ge c\}}]+\lambda(c)\E_P[X\1_{\{X<c\}}]}
        {P(X\ge c)+\lambda(c)P(X<c)} .
\]
The expected monetary payoff solves this equation whenever it is at or below \pounds60, since $\lambda(c)=1$ there. The means of the original lotteries are $50$ and $45$. Mixing with a sure $z$ with weight $3/4$ gives means $\tfrac14(50)+\tfrac34z$ and $\tfrac14(45)+\tfrac34z$. For $z\in\{0,60\}$, both means are in the range where $\lambda(c)=1$, giving the certainty equivalents in the first three rows of \cref{tab:reversal}. In each original lottery the low prize is the only shortfall, with probability $1/2$. For $z=0$, the common prize and the original low prize both fall below the certainty equivalent, giving a probability of disappointment of $7/8$ in each mixture. For $z=60$, the only shortfall is the original low prize, with probability $1/8$ in each mixture.

For $z=100$, $P_{100}=\tfrac18\delta_0+\tfrac78\delta_{100}$ and $Q_{100}=\tfrac18\delta_{10}+\tfrac18\delta_{80}+\tfrac34\delta_{100}$. With $\lambda=3$, the weighted averages are
\[
\frac{(7/8)100}{7/8+3/8}=70,
\qquad
\frac{(3/4)100+(1/8)80+(3/8)10}{3/4+1/8+3/8}=71 .
\]
Both values are in the region where $\lambda(c)=3$ and strictly between the low and high prizes of the corresponding original lotteries. Each is below the common sure payoff. In each case, the expected value of the local index is zero when
exactly the prizes below the proposed certainty equivalent are
treated as disappointments. The proposed values are therefore the
unique certainty equivalents. In each mixture the only shortfall is the original low prize, with probability $1/8$.

\endgroup

\begingroup
\interlinepenalty=10000

\endgroup

\end{document}